# Overcoming Stochastic Flux Trapping in Superconducting Circuits

Brenna Petrelli, Joshua Bedard, Anthony D’Addario, Ryan Laing, Jonah Britton, Jacob Franklin, Kyle Jackman, Lieze Schindler, Johannes Delport, Tessa Hall, Paul Rossouw, Joel Howard, Coenrad Fourie, Daniel Yohannes, Ilya Sochnikov[♦], and Oleg Mukhanov[♦*]

*Brenna Petrelli, Joshua Bedard, Ryan Laing, Jonah Britton, and Jacob Franklin are with the Department of Physics at the University of Connecticut, Storrs, CT, 06269 USA.*

*Ilya Sochnikov is with the Institute of Material Science, The Department of Material Science and Engineering, and The Department of Physics at the University of Connecticut, Storrs, CT 06269, USA.*

*Kyle Jackman and Johannes Delport are with SUN Magnetics, Stellenbosch, 7600, South Africa.*

*Lieze Schindler, Tessa Hall, Coenrad Fourie, and Paul Rossouw are with SUN Magnetics & Stellenbosch University, Stellenbosch, South Africa.*

*Anthony D’Addario, Joel Howard, Daniel Yohannes, and Oleg Mukhanov* are with SEEQC, Inc., Elmsford, NY 10523, USA.*

[♦] Equal contribution
[*] Corresponding author. Email: omukhanov@seeqc.com

**Magnetic flux trapped as quantized vortices can severely compromise reliability and scalability of superconducting circuits. Here, we demonstrate deterministic control of Abrikosov vortices enabled by a dual-transition-temperature architecture. This architecture introduces a unique vortex dynamics regime circumventing strong vortex pinning by relying on an auxiliary superconducting layer with both a higher transition temperature and enhanced vortex mobility, allowing vortices nucleated during cooling to be actively transported into trapping sites using integrated current lines. Scanning SQUID microscopy directly reveals vortex transport and complete clearing of protected regions across a broad range of magnetic fields. Calculations of the free-energy landscape elucidate the physical mechanisms governing vortex transport. We demonstrate this approach in complex multilayer circuits, restoring the operating margins of superconducting digital electronics even without magnetic shielding. By enabling deterministic redistribution of stochastically trapped vortices, our results establish a pathway toward reliable, scalable superconducting technologies for quantum information processing and energy-efficient computing.**

Superconducting integrated circuits exploit the low power dissipation, rapid switching, low-noise operation, and natural flux quantization of superconducting materials. These properties underpin high-performance systems for digital logic, quantum information processing, analog-to-digital conversion, and precision sensing [1–9].

However, the performance and reproducibility of these circuits remain highly susceptible to magnetic flux trapped during cooldown through the superconducting transition. Flux can be captured in patterned superconducting loops or enter type-II superconducting films as Abrikosov or Pearl vortices. Depending on their location, the trapped vortices can induce spurious currents in circuit elements reducing or even completely suppressing operating margins, introduce frequency shifts and excess microwave loss, and increase error rates [10–13]. Microwave measurements further show that vortex motion can produce dissipation, excess noise, and nonlinear response in superconducting resonators and films [14–16]. Trapped flux therefore represents an increasingly critical obstacle as superconducting circuits become greater in size (area), density, and complexity to meet today’s technological demands.

Most existing flux-management approaches are passive. Massive multi-layer magnetic shielding reduces the number of vortices introduced into a device during a cooldown. The patterned holes, antidots, and elongated openings (moats) in superconducting films provide energetically favorable locations in which flux can be trapped away from sensitive circuit elements with careful control of the cooldown rates [10,17–20]. Scanning magnetic imaging has directly shown the tendency of vortices to accumulate near moat structures in patterned niobium films [19,20]. With vortex density sufficiently low in a well-shielded environment, appropriate moat and wires geometries can capture most of the entering flux and improve the cooldown reproducibility [18,21].

Nevertheless, passive structures do not prescribe the trajectory of each vortex and cannot guarantee that all flux will reach benign locations. As a result, flux trapping remains a problem even in heavily shielded environment with shielding factors of exceeding $\sim 10^4$ to $10^5$ in double magnetic shields of appropriate geometries or employing active magnetic shielding[22]. At increased applied or residual field, vortices can remain in nominally protected regions between moats, where their negative influence on nearby active circuitry persists[20]. Thus, passive mitigation can reduce the probability of detrimental trapping but does not generally establish a deterministic flux-free state. Moreover, the requirement of substantial magnetic shielding does not work well with the superconducting system scaling when a large number of chips would be integrated in a cryostat.

Active manipulation provides a complementary route in which vortices are moved after they have entered a superconducting film. Patterned pinning landscapes, local probes, current-induced forces, and ratchet mechanisms have all demonstrated varying degrees of control over individual vortices or multi-vortex states [23–31]. Recently, chip-integrated conductors were used to perform local push-and-pull operations and shuttle an individual vortex between designated sites with submicrometer precision [30]. Our recent work demonstrated a related active-manipulation concept at the single-vortex level in an all-Nb two-layer test structure [32]. Thermal annealing methods can improve circuit operation reproducibility, but they rely on vortices spontaneously and stochastically reaching the intended trapping structures [33,34]. These methods can be challenging and hardly extendible to work in high integration density multi-layer integrated circuits typical for digital and mixed-signal applications. In our view, a practical method must relocate stochastic vortex ensembles in a deterministic way, and transport flux over distances comparable to the practically-relevant spacing between circuit structures and engineered moats of about 100-micron distance or more. It must also evade the strongly nonuniform pinning landscape created when vortices become trapped directly in a geometrically, structurally, and materially complex superconducting integrated circuit. All these need to be achieved in lightly-shielded environment (~5-10x shielding factor or less) to enable scalability to systems comprised of a large number of superconducting chips. This problem long considered unsolvable before the present work.

To address these challenges, we introduce a dual-transition-temperature architecture by completely separating the flux-management function from the active circuit layers. The typical superconducting layer stack is augmented with additional layers forming a driveline network and high transition temperature superconducting vortex-transporting and vortex-holding plane. This highest-transition-temperature NbN plane serves as a dedicated layer for sweeping and capturing vortex matter, while the lower-transition-temperature multilayer Nb circuit remains normal during the flux-management operation and therefore does not interfere with vortex sweeping. In the temperature interval between the NbN and Nb transitions, vortices reside in the largely unpatterned NbN layer and form a highly mobile vortex medium that can be transported in a controlled manner to the engineered moats, while the multi-layer, highly-patterned Nb circuit layers do not yet develop the heterogeneous superconducting pinning landscape associated with its wiring, junctions, vias, and local defects. The material hierarchy therefore avoids the difficult obstacle of depinning vortices from this superconducting multi-layer Nb circuit by capturing the flux in a dedicated higher-transition-temperature layer before the active circuit becomes superconducting. Conceptually, this method allows us to reduce flux management in a complex patterned, highly non-uniform superconducting layered structure to a simple single-layer system with well-defined vortex trapping properties.

Using scanning SQUID microscopy, we are able to detect the individual vortex location with high accuracy. We image the magnetic landscape of the dual transition temperature NbN/Nb devices before and after sequentially pulsing the integrated driveline network at temperatures below $T_c$ of NbN. We first demonstrate directional sweeping of vortex ensembles into moats and verify that the sweep direction reverses with the pulse sequence and current polarity. We then map the residual vortex population as a function of temperature and pulse amplitude, revealing a finite clearing band in which increased current compensates for reduced vortex mobility at lower temperature. Using parameters selected from this operating region, we evaluate the protocol across a range of applied fields and initial vortex densities. The results demonstrate complete clearing over a broad field interval and substantial partial clearing at higher vortex populations, establishing a route to capture and reposition the trapped flux in the dedicated higher-transition-temperature layer before the lower-transition-temperature Nb circuit becomes superconducting. Furthermore, we demonstrate this method of flux clearing in a superconducting multilayer SQUID device. Finally, our dual-$T_c$ method is extended to a standard SFQ circuit placed in an unshielded environment. We are able to perform a repeatable and deterministic restoration of circuit operation bias margins starting from the initial heavily suppressed by trapped flux state.

## Results

We first demonstrate that the dual-transition-temperature architecture enables deterministic transport and capturing of vortex matter. Figure 1 shows scanning SQUID images acquired before and after applying sequential current pulses to the integrated Nb drivelines while the vortices reside in the higher-$T_c$ NbN layer. Before pulsing, discrete magnetic-flux features are distributed throughout the region between the four parallel drivelines. After pulsing, this region is largely depleted of flux, while an enhanced, elongated magnetic signal appears along the destination moat, indicating that the displaced flux has accumulated there. Reversing both the driveline order and current polarity reverses the direction of transport for both vortices and antivortices. See also Figures S11-S13 for extended data. These measurements demonstrate controlled redistribution of trapped flux.

To understand how the microstrip pulse sequence manipulates trapped flux, we calculated the position-dependent Gibbs energy change of a single test vortex in a two-dimensional finite-element representation of the patterned 40 nm NbN film (Figure 2a). The calculation uses thin-film London-Pearl electrodynamics [35,36] and includes the device geometry, a uniform perpendicular magnetic field, prescribed currents in drivelines I1-I4, and quantized phase winding for the test vortex and the fluxoids assigned to each moat. A zero-normal-sheet-current condition, $\boldsymbol{K} \cdot \hat{\boldsymbol{n}} = 0$, was imposed at the film and moat boundaries, and the triangular mesh was refined near driveline edges and moat corners. We adopted the zero-temperature penetration depth $\lambda_0 = 500$ nm and coherence length $\xi_0 = 4$ nm. At $T = 11.23$ K, with $T_c = 12.75$ K, these parameters give $\lambda(T) = 868$ nm, $\xi(T) = 11.6$ nm, and a Pearl length $\Lambda = 2\lambda^2/d = 37.7$ μm. Because $\Lambda$ is comparable to the moat separation, the vortex-moat interaction and resulting Gibbs energy landscape are intrinsically non-local. The change in the Gibbs energy is evaluated as,

$$\Delta G(\boldsymbol{r}_v) = \Delta_{\boldsymbol{r}_v}[U_B + U_K - W_{src}]$$

where $\boldsymbol{r}_v$ is the location of test vortex location, $U_B$ and $U_K$ are the magnetic-field and condensate kinetic energies, respectively, $W_{src}$ is the work performed by the fixed field and current sources, and $\Delta_{\boldsymbol{r}_v}$ denotes the energy difference relative to the chosen reference configuration.[37–39] The resulting force on a vortex of sign $q = \pm 1$ is evaluated as,

$$\boldsymbol{F}_v = -\nabla_{\boldsymbol{r}_v} G = q\Phi_0 \boldsymbol{K}_{bg}(\boldsymbol{r}_v) \times \hat{\mathbf{z}}$$

where $\Phi_0 = h/2e$ and $\boldsymbol{K}_{bg}$ is the background sheet current with the singular self-current of the test vortex removed. The energy reference is arbitrary; only energy differences, gradients and barriers within each profile are compared.

At zero driveline current, the moats form pronounced local minima separated from the surrounding film by edge barriers (Figure 2c). Here $L$ and $R$ denote the left and right moat occupancies, excluding the test vortex. Under balanced loading, increasing $L = R$ progressively lowers the inter moat region relative to the moat minima (Figure 2c). Under asymmetric loading representative of left-to-right transport, increasing $R$ raises the energy of adding a further vortex to the receiving moat and increases its entry barrier (Figure 2d). The condition $\Delta G = 0$ for adding a vortex, previously used to identify the onset of vortex trapping in superconducting strips and moat-protected films**,**[37,40] therefore represents an equilibrium acceptance crossover rather than a hard storage limit. Even after addition of the next vortex becomes energetically unfavorable, the local moat minimum persists and retains previously captured flux. The smallest calculated retention barriers during the later pulse stages are approximately $1.6 \times 10^2\ k_BT_c$, well above the conservative 25-30 $\mathrm{k_BT_c}$ stability scale used here. This metastability is consistent with the elongated, spatially unresolved moat signals observed by scanning SQUID microscopy. Because the barriers depend on the full surrounding current and field landscape, including moat geometry, nearby film boundaries, temperature, applied field and neighboring trapped flux, the calculation does not imply a universal moat capacity.

The current-density distribution is most strongly concentrated at the moat corners (Figure 2b). For a constructively superposed case representing 21 trapped flux quanta and an applied field $B_a = 20\ \mu\mathrm{T}$, the largest sampled current density was approximately $1.4 \times 10^9\ A\ \mathrm{m}^{-2}$, or 0.12 of the ideal Ginzburg-Landau depairing current density. This comparison does not indicate pair breaking over the experimentally explored range. However, the London solution is least reliable within approximately one coherence length of an ideal sharp corner, where nonlinear current crowding and order-parameter suppression are expected first.[41] It should therefore be regarded as a consistency check rather than as a means of assigning a limiting moat occupancy.

The driveline current adds a spatially varying Lorentz term to the vortex potential. Applying 1 mA to I1-I4 in sequence translates the region of largest Gibbs-energy gradient across the active region (Figure 2e), producing a moving potential slope that directs the vortex towards one moat. Reversing the current polarity or vortex sign reverses the force and hence the transport direction, in agreement with the experimentally observed reversal of vortex and antivortex motion.

The force generated by any one driveline is strongly localized and becomes small before the next line is reached (Figure 2f). A continuous hand-off between adjacent drivelines is therefore limited by the force minimum between them. When equal currents are applied to a neighboring pair, the overlapping force profiles produce two maxima separated by a finite inter-line minimum (Figure 2g). This minimum, rather than the peak force directly beneath a driveline, sets the minimum force available for transport across the array.

Having established deterministic vortex transportation supported by the theoretical modelling above, we next determine the conditions under which vortex clearing is most effective. Figure 3 shows the residual vortex population after pulsing as the pulse temperature is varied while the pulse amplitude is held constant. The initial vortex population remains approximately six to eight vortices throughout the series, reflecting the reproducible average vortex density produced by the applied field together with the stochastic spatial configuration generated during each thermal reset. In contrast, the residual vortex count depends strongly on pulse temperature. At the lower end of the measured range, most of the initially trapped vortices remain between the moats. Increasing the pulse temperature produces a rapid reduction in the residual vortex count, followed by complete clearing over an approximately 12.40–12.48 K interval. At still higher temperatures, vortices persist in the region of interest. The corresponding SQUID images show the disappearance of isolated interstitial vortices and the development of concentrated flux signals in the neighboring moats. Efficient clearing therefore occurs only within a bounded temperature interval rather than improving monotonically as the pulse temperature is increased.

The observed temperature dependence suggests that vortex mobility is only one part of the operating condition. We therefore examine how the optimal clearing window evolves with pulse amplitude. Figure 4 shows representative measurements obtained at an applied field of 0.011 G. See also Figures S2-S10 for extended data. The before-pulsing data contain approximately 7–15 vortices within the region of interest and do not exhibit the low-count intervals observed after pulsing, indicating that the variations primarily reflect the stochastic vortex configuration following repeated thermal resets rather than a systematic dependence on the subsequently selected pulse temperature.

The after-pulsing data exhibit a distinct clearing window for each applied current. Within these windows, the residual vortex count falls to zero or nearly zero, whereas temperatures outside the window leave a substantial fraction of the initial vortices in the protected region. Importantly, the position of the clearing window shifts systematically with pulse amplitude. The highest measured amplitudes produce clearing at lower temperatures, while progressively smaller amplitudes require operation progressively closer to the superconducting transition. For example, successful clearing occurs below approximately 10 K for the 6.32 mA series but shifts toward approximately 12 K for the 2.71 mA series, with intermediate currents producing intermediate operating temperatures. This inverse relationship indicates that pulse amplitude and temperature are coupled operating parameters: reduced vortex mobility at lower temperature must be compensated by a larger Lorentz driving force, whereas a smaller current is sufficient when the vortices are more mobile closer to the superconducting transition. Open symbols identify localized pinning sites associated with SQUID-sample contact and were excluded from the counted mobile-vortex population.

Combining these individual temperature sweeps reveals the full operating space of the device. Figure 5 summarizes eight pulse-temperature series acquired at the same intermediate vortex density of 0.011 G. The resulting phase-space map displays a diagonal band of low residual vortex count extending from the high-current, low-temperature region toward the low-current, high-temperature region. Measurements outside this band retain substantially larger vortex populations, while counts of nine or more vortices are grouped using the darkest value of the color scale. The finite width of the low-count band shows that a range of current-temperature combinations can successfully clear the device, although the acceptable operating region shifts systematically with temperature. This phase-space map therefore provides a direct route for selecting an appropriate pulse amplitude and temperature before evaluating the protocol over a wider range of vortex densities.

To relate this measured operating window to the theoretical force, we introduce weak pinning in our model in the NbN film by a local reduction of the superconducting condensation energy over the vortex-core scale [42–47]. The corresponding maximum restoring force was written as

$$F_p(T) = \max_r \left| \frac{\partial U_p(r,T)}{\partial r} \right|$$

where $U_p$ is a core-scale pinning potential determined by the overlap between the vortex core and a weak defect[44,45]. The threshold for deterministic depinning is then obtained from $F_{gap}(I,T) = F_p(T)$, where $F_{gap}$ is the minimum force between adjacent drivelines. Although the driveline force decreases as $T_c$ is approached, the weak-pinning force decreases more rapidly, so progressively smaller currents can depin vortices at higher temperature (Figure 2h). The resulting intersections reproduce the diagonal current-temperature trend of the experimental operating map and lie near, but generally below, the lower boundary of the low-vortex-count band in Figure 5. This difference is consistent with the model describing local depinning from an idealized weak defect, whereas complete experimental clearing also requires transport across the full device and is influenced by spatially heterogeneous pinning, finite pulse duration, curved trajectories and vortex-vortex interactions. The quasistatic calculation therefore identifies the mechanism and a lower-bound design criterion but does not predict capture probability or the number of vortices remaining after a finite pulse.

Together, the calculations identify three essential ingredients of deterministic clearing: a translating Lorentz-force landscape generated by the driveline sequence, an inter-line force minimum that sets the depinning threshold, and persistent moat-edge barriers that retain the displaced flux.

The preceding measurements (Figure 5) identify a robust operating window, but they are performed at a single representative vortex density. The key practical question is whether one calibrated pulse sequence remains effective over the broader range of magnetic fields expected during device cooldown. To test this, we selected an operating point from the clearing map (4.51 mA, 11.23 K) and measured the clearing performance while systematically varying the applied out-of-plane magnetic field (Figure 6).

Before pulsing, the vortex population increases approximately with the magnitude of the applied field, reaching about 25 vortices within the region of interest near the limits of the measured range (Figure 6). Reversing the applied field reverses the magnetic contrast of the trapped-flux features while producing a comparable increase in vortex number. Following pulsing, the vortex count is substantially reduced over the entire measured field range. Complete clearing is observed over approximately −0.12 to +0.10 G. See also Figures S14-S16 for extended data. Outside this interval, the protocol continues to remove most of the trapped flux, reducing initial populations approaching 25 vortices to fewer than approximately eight. The magnetometry images similarly show depletion of the inter-driveline region accompanied by increased flux accumulation within the moats. The nearly symmetric response for positive and negative applied fields confirms that the transport mechanism is insensitive to vortex polarity. Together, these measurements demonstrate that a single calibrated operating point can actively clear vortex matter over a broad range of magnetic fields highlighting the practicality and effectiveness of this method for real superconducting integrated circuits.

To further validate this method, we perform measurements of a device incorporating a complete six-metal-layer superconducting circuit, in which the NbN flux-management layer is integrated beneath the multilayer Nb circuitry. Figure 7 shows scanning SQUID microscopy measurements of the device before and after the application of the clearing pulse sequence. Following cooldown in a small background magnetic field, vortices are observed within the SQUID circuit region, including vortices whose magnetic signatures are partially obscured by the superconducting Nb wiring. We then apply sequential 2.5 mA, 50 ms pulses with a 25 ms overlap to the four integrated drive lines at 9.2 K. After pulsing, the vortices are displaced from the region containing the SQUID detection circuit and accumulate in the engineered moat regions, while the total vortex population remains conserved.

Finally, we investigate and optimize our flux clearing approach with electrical testing of a real SFQ circuit with the integrated flux clearing infrastructure fabricated using a standard five-superconducting-layer process [48] with an additional bottom NbN flux-management layer and a top Nb drive line layer (Figure 8). The circuit selected for the experiment was a standard digital circuit, which contains all representative SFQ circuits [49] including an input dc/SFQ converter based on a dc SQUID with an integrated RS flip-flop (RSFF), several stages of a Josephson Transmission Line (JTL), and a toggle flip flop (TFF) with an SFQ/dc junction pair. The test circuit is biased by two dc bias lines: $I_{main}$ and $I_{out}$, powering the digital part (dc/SFQ, RSFF, JTL, TFF) and the output SFQ/dc junction pair, respectively. To evaluate the effectiveness our flux clearing method, we re-tested our samples both with a double magnetic shield, providing $\sim 10^5$ reduction of an ambient magnetic field, and without any shields.

Flux trapping typically manifests itself as complete suppression or partial degradation of operating margins. The circuit was characterized using the operating ranges of the main bias current $I_{main}$, output bias current $I_{out}$, and input-drive amplitude. A simple estimate using Earth magnetic field of ~0.5 G suggests that the circuit area may contain ~ 240 vortices if no shields are used. Between measurements, the device was manually defluxed by warming to 16 K, above the transition temperatures of all layers, and then re-cooled to establish a new heavily trapped-flux state. From this state, the device was warmed to 8.8 K, immediately below the Nb transition (~8.9 K). The temperature of 8.8 K was chosen below the measured Nb $T_c$ so that the Nb layers do not become normal, which would allow the trapped-flux configuration to reorganize during the subsequent cooldown. This helps isolate flux redistribution produced by the pulse sequence from changes caused by thermal re-trapping alone. The application of the pulse sequence is designed to bring the circuit over the $T_c$ of Nb but to keep it below the $T_c$ of the bottom NbN layer.

The most effective protocol identified in these measurements was a paired-sweep sequence in which neighboring drive-lines were pulsed simultaneously and the active pair was translated from the lower to the upper side of the circuit, Figure 8(b). Each pair received a 0.75 mA pulse for 50 ms followed by a 200 ms interval before activation of the subsequent pair, after which the device was cooled to 3.5 K for electrical characterization. Here, positive current pulses correspond to current flow along -x in the Nb driveline, producing an oppositely directed sheet current along +x in the underlying NbN layer. Together with the ambient-field orientation, for which the vortices point into the plane ($q = -1$), the Lorentz-force relation gives a force along +y, toward Ch4. Therefore, this paired-sweep sequence is intended to progressively translate vortices upward across the circuit.

A representative application of the paired-sweep protocol demonstrates substantial recovery of the circuit operating margins, Figure 8(c), consistent with redistribution of trapped flux away from sensitive circuit regions. See also the Supplementary Material including Figures S18-S19 for details and additional control experiments. The applied pulse protocol generally improves the operating margins across the three measured parameters, providing circuit-level evidence that the integrated drive line and vortex-management layers can deterministically mitigate performance degradation associated with trapped flux even in an unshielded environment.

## Discussion

During a normal cooldown in presence of a uniform magnetic field, the flux is captured in multi-layer superconducting circuit with complex pinning landscape associated with the circuit wiring, vias, junctions, and fabrication defects. Such a landscape prevents the guaranteed capture of magnetic flux in the specially engineered moats leading to an unpredictable, probabilistic configuration of the trapped flux. The central advance of this work is the introduction of a dual-transition-temperature architecture that separates flux management from the active superconducting circuit. The superconducting multi-layer circuit is brought to a region between two critical temperatures either during the initial cooldown or by warming up from the temperature of operation. The higher-$T_c$ NbN plane retains the trapped magnetic flux which was captured there during the cooldown while the lower-$T_c$ Nb multilayer circuit with complex pinning landscaped is still or becomes normal. The largely unpatterned higher-$T_c$ NbN provides a comparatively uniform layer with only flux dump moats present. By activation of the control lines, the vortex matter can be deterministically transported to and accumulated in the flux dumps. Then, the circuit is cooled down below the lower $T_c$ of the rest of the circuit layers in the reduced magnetic field around the active circuit areas created by the flux repositioning to the flux dumps.

This approach differs fundamentally from attempts to remove vortices after they have already become trapped within a completed superconducting circuit or relaying on stochastic annealing by repeated defluxing cycles by bringing the entire integrated circuit or its parts to a normal state and cooling it back down. The key is in active deterministic redistribution of magnetic flux across the superconducting circuit area using Lorentz forces. The scanning SQUID measurements show that the method operates on stochastic ensembles of vortices and antivortices, rather than only on isolated vortices placed at known locations. Sequential current pulses clear flux from the region between the drivelines and concentrate it in the adjacent moat. Reversing the driveline order and current polarity reverses the direction of transport, supporting a controlled Lorentz-force mechanism rather than a stochastic thermodynamic effect. The device thus combines active transport through the NbN layer with passive retention in engineered moat structures.

Reliable clearing occurs within a bounded pulse-amplitude and pulse-temperature region. At lower temperature, reduced vortex mobility requires a larger driveline current, whereas smaller currents are effective closer to the NbN transition. The diagonal low-count band in the phase-space map captures this balance between the driving force and the temperature-dependent mobility of the vortex system. Pulse amplitude and temperature should therefore be treated as coupled operating parameters rather than optimized independently. The finite width of the clearing band is encouraging for implementation because it indicates a practical operating margin, although its position will depend on the materials, device geometry, local pinning landscape, the quality of the NbN transport layer.

Once calibrated, the same pulse sequence remains effective over a broad range of magnetic fields and initial vortex densities. Complete clearing is observed from approximately −0.12 to +0.10 G, while substantial partial clearing persists when the initial population approaches 25 vortices. The nearly symmetric response for opposite field polarities shows that the method is not restricted to one vortex sign. The method works with a 100% efficiency for up to about a fifth of the Earth magnetic field and for flux-clearing areas of a ~80 micron between moats.

Furthermore, the demonstration in fully integrated six-metal-layer and eight-metal-layer circuits is particularly significant because these verify the central premise of the architecture under the conditions that make conventional vortex removal difficult. In a practical multilayer circuit, vortices encounter a heterogeneous pinning landscape arising from wiring, vias, junctions, and other patterned structures. The fact that the clearing protocol remains effective in this environment indicates that separating flux management into a higher-$T_c$ NbN layer can largely decouple vortex transport from the complexity of an active circuit. The electrical measurements further connect the vortex redistribution to the operation of the circuits. Thus, the principal advantage of the dual-$T_c$ approach is not simply improved vortex mobility, but the ability to perform flux management before the active circuitry becomes superconducting, while retaining the ability to verify its impact on a functioning device. This separation provides an important architectural pathway for scaling deterministic flux management to increasingly complex superconducting integrated circuits.

## Summary and Conclusion

We have demonstrated a deterministic strategy for achieving the flux-free state of superconducting circuits. By combining a higher-transition-temperature NbN layer with a lower-transition-temperature Nb circuit, magnetic flux is captured and retained in a dedicated vortex-management layer (NbN), then actively transported using integrated drivelines to be confined within the engineered moats before the active Nb circuit becomes superconducting. This dual-$T_c$ architecture separates flux management from circuit operation, avoiding the need to depin vortices from the complex pinning landscape of a patterned multilayer superconducting device.

Using scanning SQUID microscopy, we directly visualized deterministic transport of vortex ensembles, identified a robust operating window defined by pulse current and temperature, and demonstrated complete clearing over a broad range of applied magnetic fields, with substantial vortex reduction maintained at higher vortex densities. Importantly, we extend this demonstration to a fully integrated five-superconducting-layer superconducting circuit, showing that flux can be actively relocated despite the complex pinning landscape of an operating device.

Furthermore, we demonstrated the extendibility of this approach to a full eight-metal layer SFQ circuit including seven superconducting layers placed in a completely unshielded environment. By activating the integrated control lines, we were able to deterministically and predictively achieve the full circuit functionality with wide margins from the initial suppressed state caused by the flux trapping. From only electrical measurements, we could not determine if the SFQ circuit area still retains some trapped flux out of the estimated 240 trapped vortices. However, the measured improvement of circuit bias margins corresponds to those obtained in the heavily-shielded environment indicative of a sufficient trapped flux redistribution.

More broadly, this work establishes a practical route for active deterministic and reproducible removal of trapped flux from superconducting integrated circuits even with complex layer structures. This work lays out a firm foundation for effective flux management in progressively complex digital and quantum circuits that will allow their scaling to increasingly large multi-chip systems required for modern superconducting energy efficient computing platforms including digital, quantum, and neuromorphic systems.

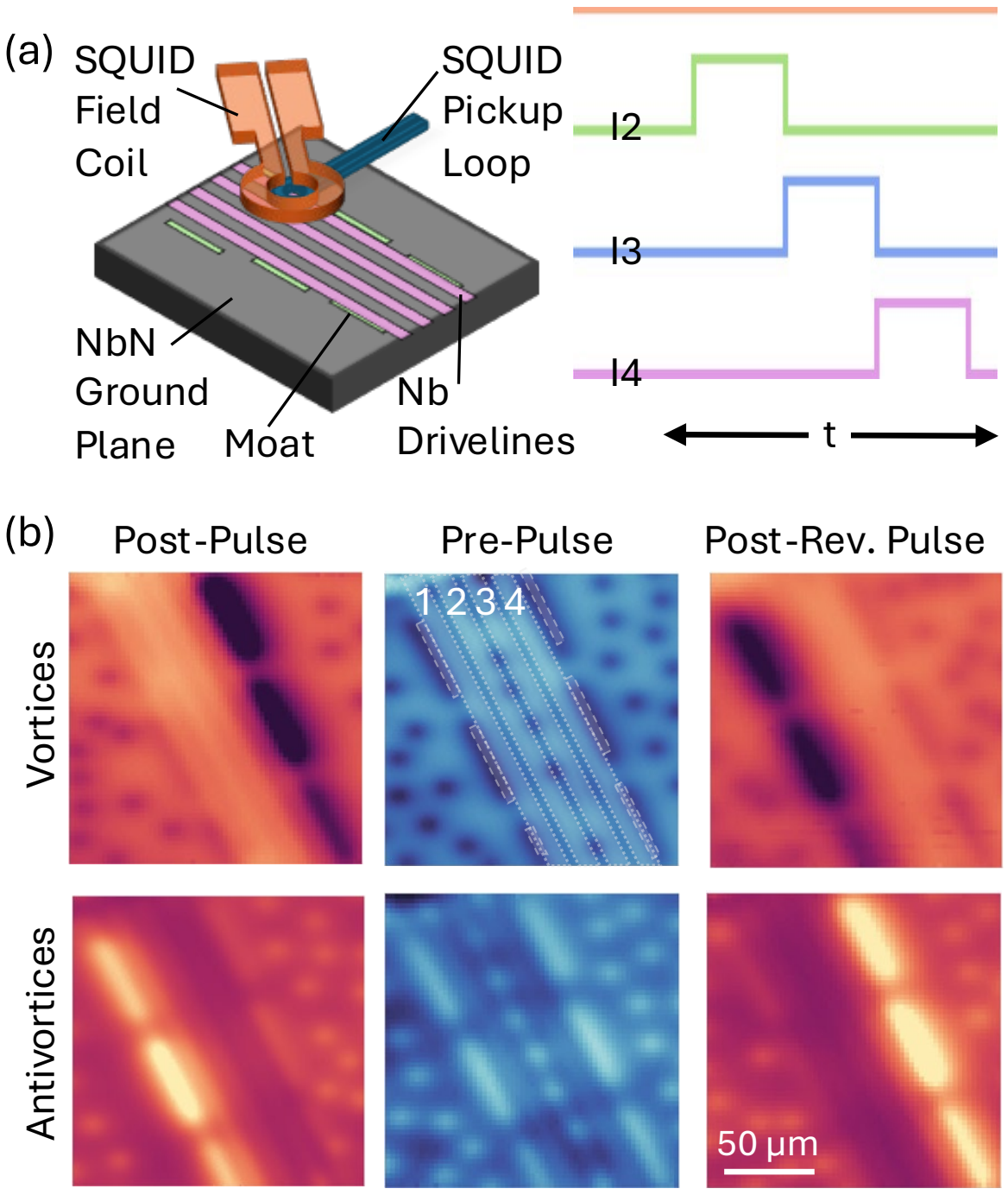

*Figure 1. Directional transport of vortex matter in the dual-transition-temperature device. (a) Schematic of the scanning SQUID microscope positioned above the device under test. The SQUID pickup loop and field coil are integrated on the same sensor chip but are shown separately for clarity. (b) Enlarged view of the device region containing four parallel Nb drivelines above the higher-transition-temperature NbN flux-management layer and adjacent engineered moats. The pulse sequence shows the order and polarity of the currents applied to the drivelines. (c) Scanning SQUID magnetometry images acquired before and after pulsing for vortex and antivortex configurations. Sequential pulses deplete the region between the drivelines and concentrate flux in the destination moat. Reversing the pulse order and current polarity reverses the direction of transport for both flux polarities, consistent with Lorentz-force-driven motion. These SSM images taken in the dual-Tc architecture device demonstrate that the Lorentz force induced on vortices by the current carrying drivelines is the primary mechanism moving vortices and can be leveraged to deterministically sweep vortices, with directional control, into moats.*

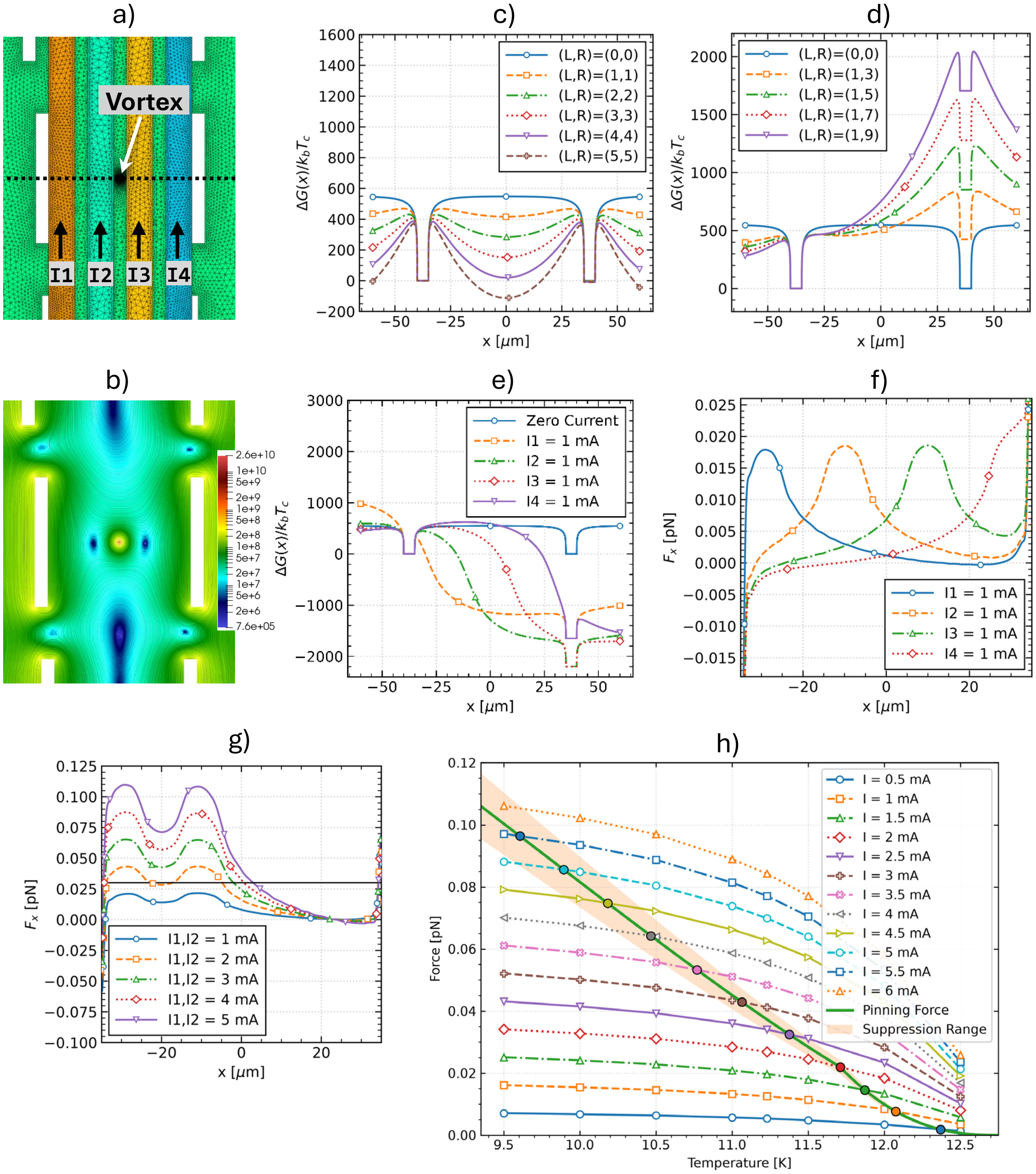

*Figure 2. Numerical origin of current-driven vortex transport and its weak-pinning threshold**. (**a) Finite-element representation of the patterned NbN film, four microstrip drivelines and segmented moats. The dotted line denotes the trajectory along which the test-vortex Gibbs free energy was evaluated. (b) Representative superconducting-current-density magnitude and streamlines for a test vortex between two moats with one flux quantum assigned to each moat in a uniform perpendicular field. Current crowding is strongest near the moat corners. (c) Zero-current Gibbs free-energy profiles for balanced left and right moat occupancies, $(L, R) = (0,0)\ to\ (5,5)$. Increasing balanced occupancy lowers the inter moat region relative to the moat minima. (d) Zero-current profiles for asymmetrically loaded states representative of transport into the right moat. Increasing $R$ raises the addition energy and entry barrier for a further vortex while preserving a local moat minimum. In **c** and **d**, $L$ and $R$ exclude the test vortex. (e) Gibbs free-energy landscape at zero current and with 1 mA applied separately to I1-I4, showing translation of the dominant energy gradient across the device. **f,** Corresponding force, $F_x = -\partial G/\partial x$, showing the localized action of each driveline. (g) Force magnitude when equal currents are applied to adjacent drivelines I1 and I2. The inter-line minimum is the*

*limiting force for transferring a vortex between drivelines; the horizontal line denotes the reference weak-pinning force. (h) Minimum inter-line driving force as a function of temperature and current, together with the calculated weak-defect pinning force. The shaded region represents the range obtained from the assumed defect-induced suppression of the local condensation energy, and the filled symbols mark the force-balance depinning thresholds used in the experimental operating map. Energy profiles are independently referenced; only differences and barriers within an individual curve are physically significant.*

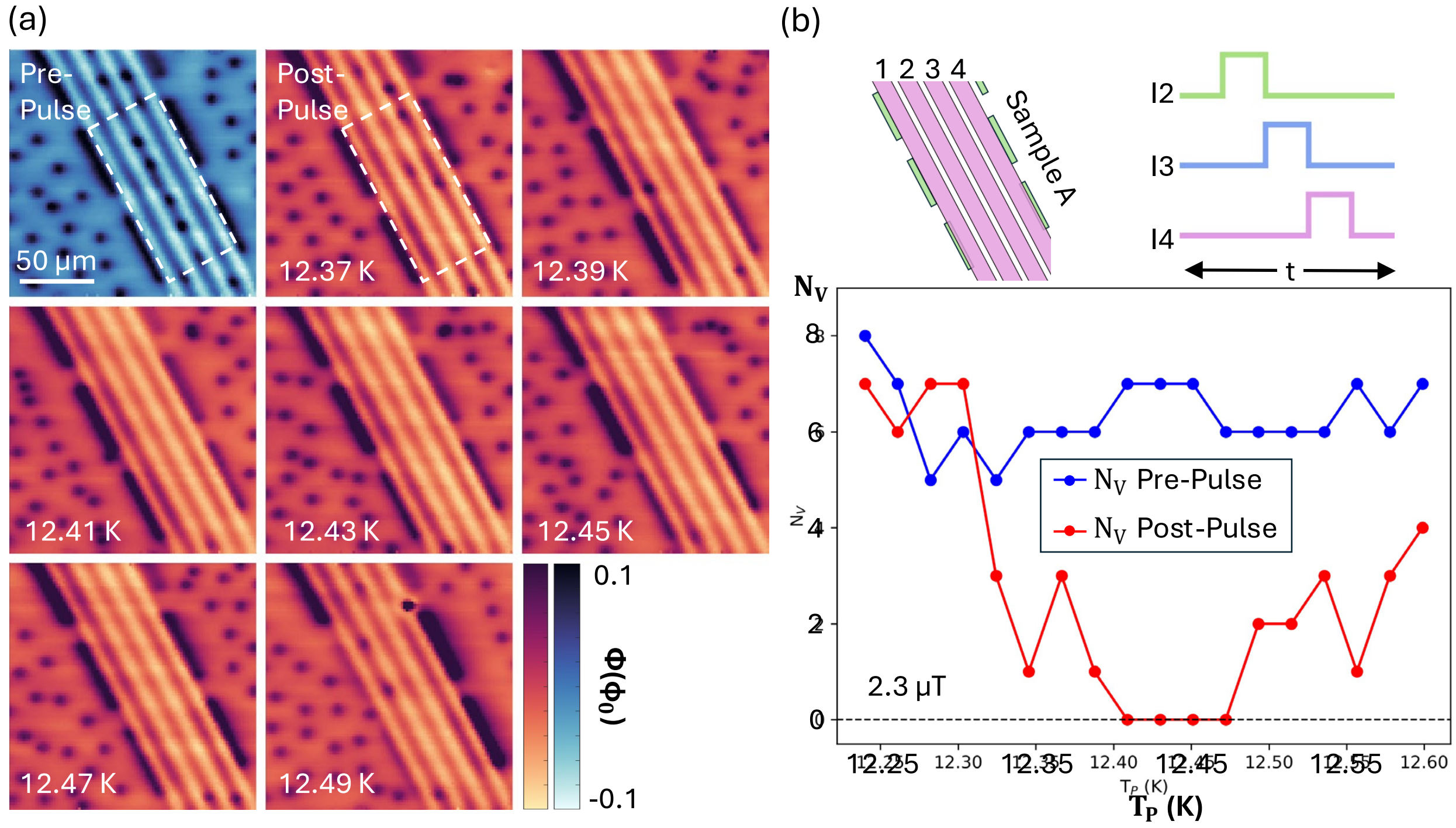

*Figure 3. Vortex clearing occurs within a bounded temperature window. (a) Scanning SQUID images acquired after applying a fixed pulse-current amplitude of 4.51 mA at different pulse temperatures. The dashed boxes define the region of interest between the moats, and the reference image shows a representative configuration before pulsing. All magnetometry images were acquired after cooling the device to 4 K. Complete clearing occurs over the narrow temperature interval from approximately 12.40 to 12.48 K. **(b)** Number of vortices in the region of interest before and after pulsing as a function of pulse temperature. The initial vortex population remains approximately constant, whereas the residual population decreases to zero only within the bounded clearing window. Measurements were performed in the device region with 15-µm-wide drivelines separated by 10 µm with a total clearing approaching ~55 microns. From this data, we observe a correlation between pulse temperature and vortex clearing such that there is an efficient window of temperatures at which to pulse to clear vortices most effectively.*

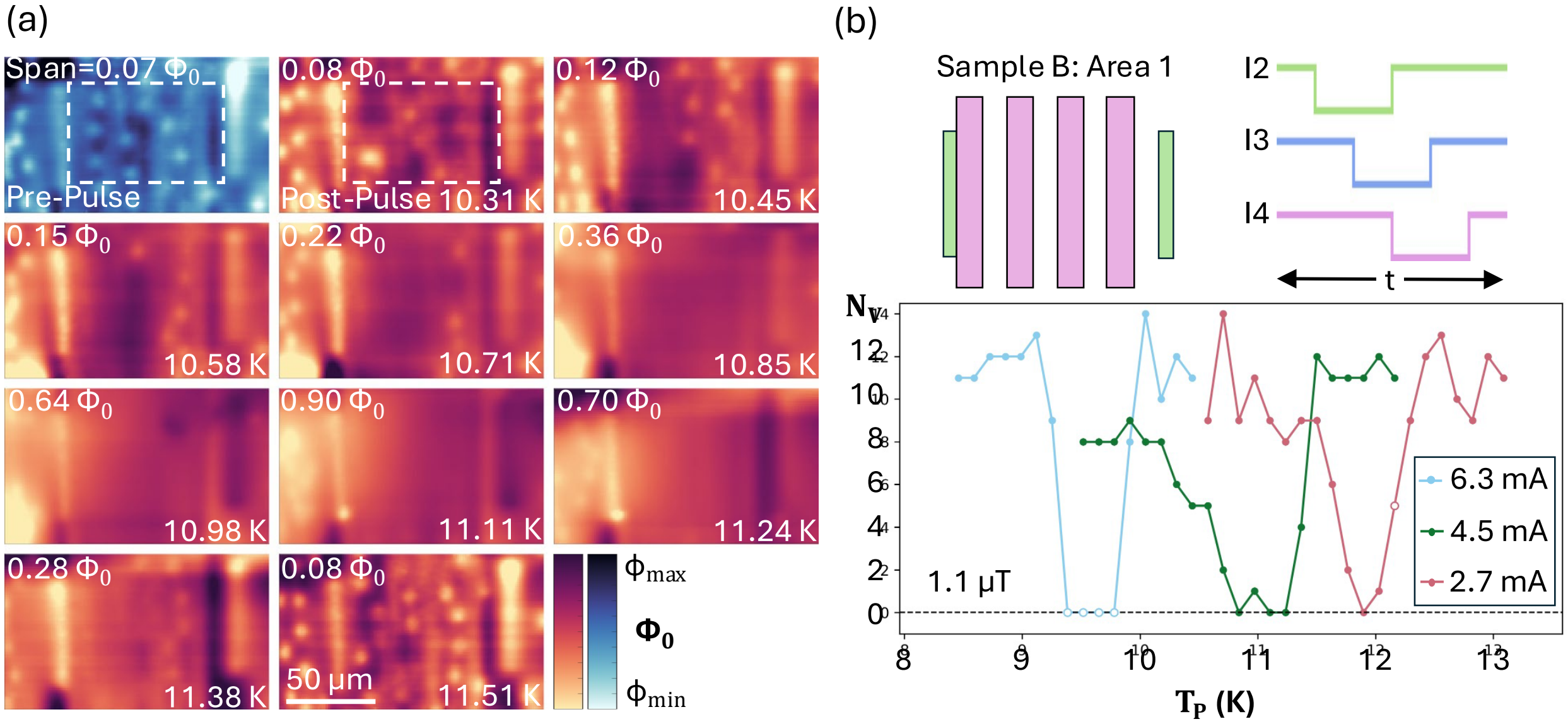

*Figure 4. Pulse current and temperature jointly determine the clearing condition. (a) Representative scanning SQUID images from a fine temperature sweep at a pulse-current amplitude of 4.51 mA, showing the temperature range in which flux is most effectively removed from the region between the moats. (b**)** Residual vortex populations after pulsing. Each current amplitude produces a distinct clearing window, which shifts toward higher temperature as the pulse current is reduced. The inverse relation between current and temperature reflects the balance between the Lorentz driving force and the temperature-dependent mobility of vortex matter in the NbN layer. Open symbols denote localized pinning sites produced by SQUID–sample contact (scratches in NbN) and are excluded from the mobile-vortex count. Measurements were performed between asymmetric moats in the region containing 10-μm-wide drivelines with 10-μm spacing, corresponding to a total clearing range of 80 μm.*

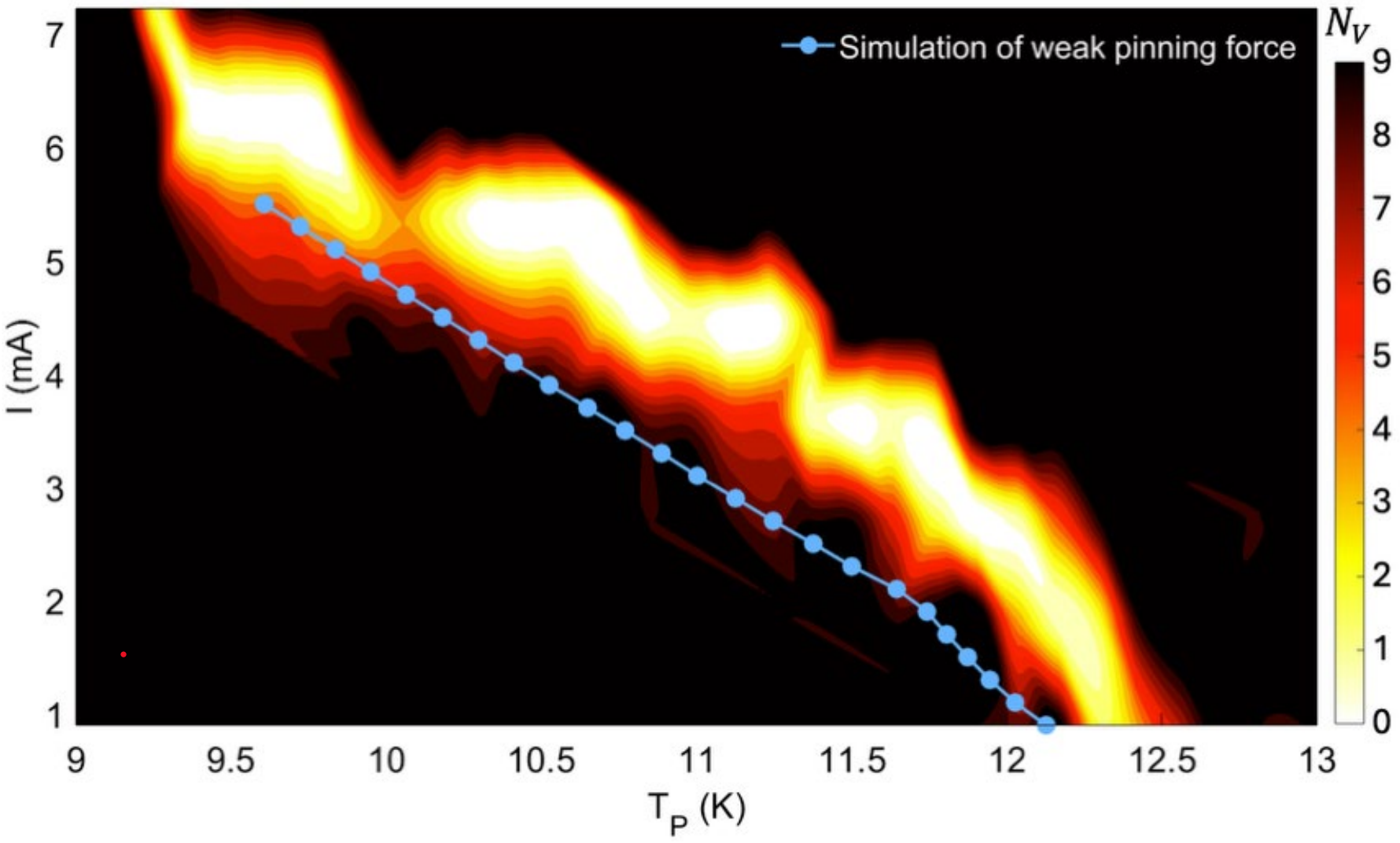

*Figure 5. Operating map for deterministic vortex clearing. Residual vortex count (colorbar) as a function of pulse-current amplitude and pulse temperature, compiled from eight temperature sweeps at an applied field of 0.011 G. A diagonal band of low residual vortex population extends from the high-current, low-temperature regime to the low-current, high-temperature regime, defining the operating space for effective clearing. The blue dotted line indicates the simulated depinning thresholds, defined by the equality of the minimum driveline Lorentz force and the weak pinning force. Counts of nine or more vortices are grouped using the darkest value of the scale. The finite width of the low-count band identifies a practical range of current–temperature combinations from which a clearing sequence can be selected. This pulse parameter optimization information can then be exploited to clear vortices at a range of different vortex densities, as shown in the next figure.*

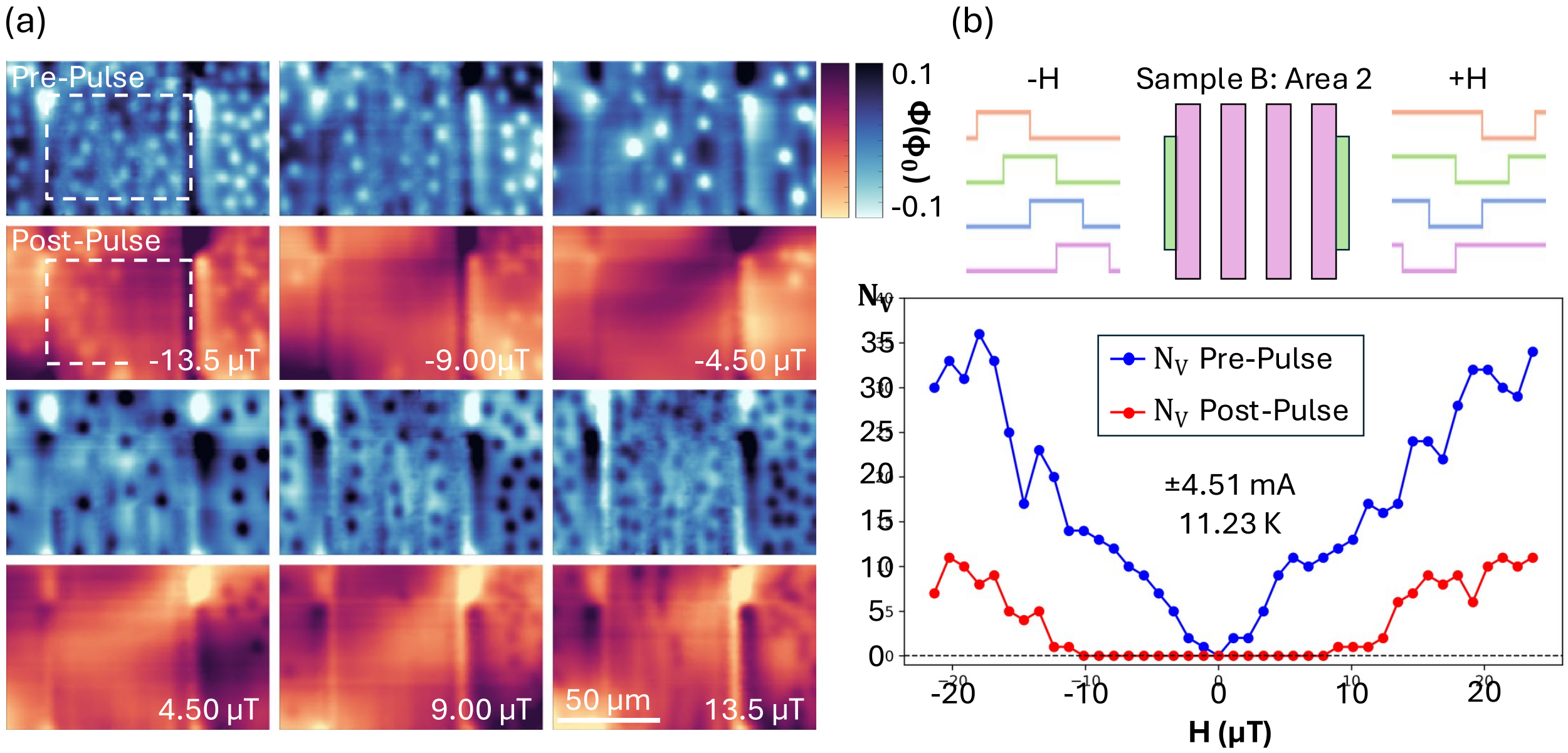

*Figure 6. Active flux clearing over a broad range of magnetic fields. (a) Scanning SQUID images acquired before and after pulsing at selected negative and positive applied fields using a pulse-current amplitude of 4.51 mA and a pulse temperature of 11.23 K. Opposite field polarities produce vortices with opposite magnetic contrast, but both are transported from the inter-driveline region into the neighboring moats. (b)Vortex population within the region of interest as a function of applied out-of-plane magnetic field. Before pulsing, the vortex number increases approximately with the magnitude of the applied field. After pulsing, complete clearing is observed from approximately (-0.12) to (+0.10) G. At larger field magnitudes, the protocol continues to provide substantial partial clearing, reducing initial populations approaching 25 vortices to fewer than approximately eight. The nearly symmetric response about zero field demonstrates operation for both vortex polarities.*

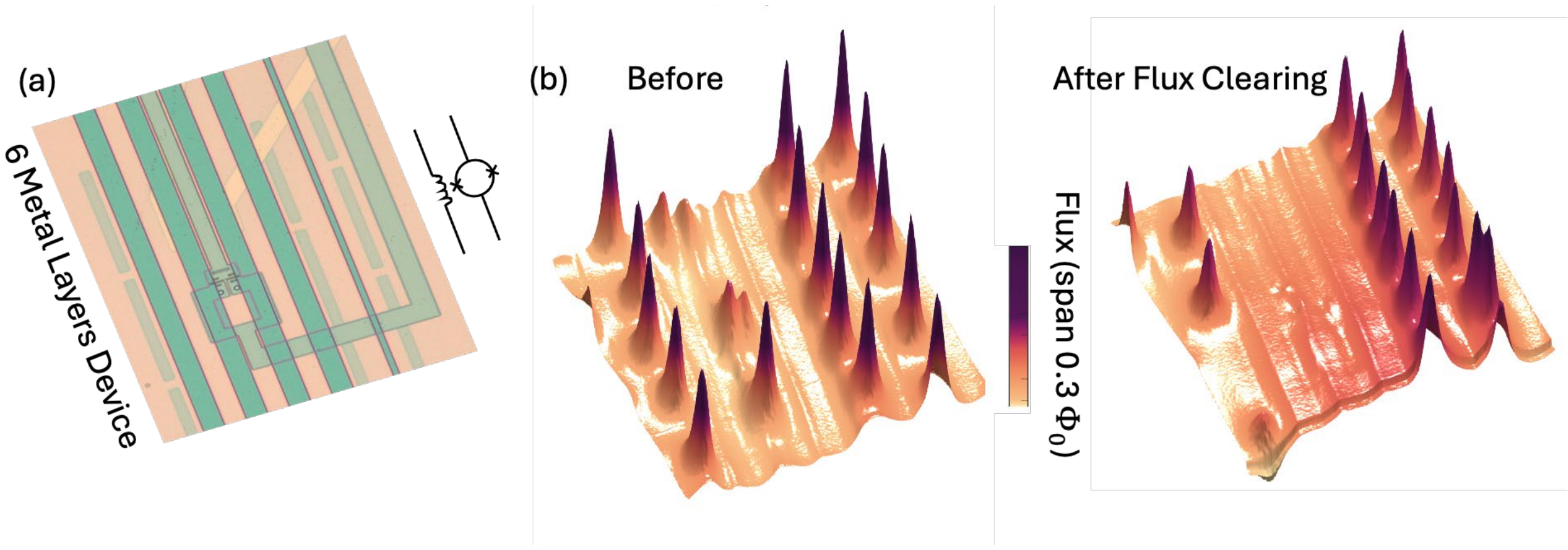

*Figure 7. Vortex management in an active 6-metal-layers integrated circuit. (a) A photo of the measured device that is made of 5 superconducting and one resistive metal layers. The bottom layer was superconducting NbN with moats, the rest of the superconducting layers are Nb: Nb ground plane, a washer-SQUID’s body with junctions and leads, modulation coil and drive lines. A simplified electrical diagram of the device shows the DC SQUID and the modulation coil. (b) Left image shows vortex configuration in a small background field of about 2 microtesla immediately after cooling below $T_c$ of Nb. Vortices are the dark peaks. The tall peaks are full vortices; the double peaks are full vortices obscured by a superconducting Nb drive line. Image size is 145 x 145 $\mu m^2$. Right image shows vortex configuration after consequent pulses of 2.5 mA, 50 ms with 25 ms overlap were applied to the four drive-lines of the devices at 9.2 K. Image is taken at temperature below $T_c$ of Nb after pulsing. Vortices have been moved from the area where the detection circuit of a DC SQUID is shown.*

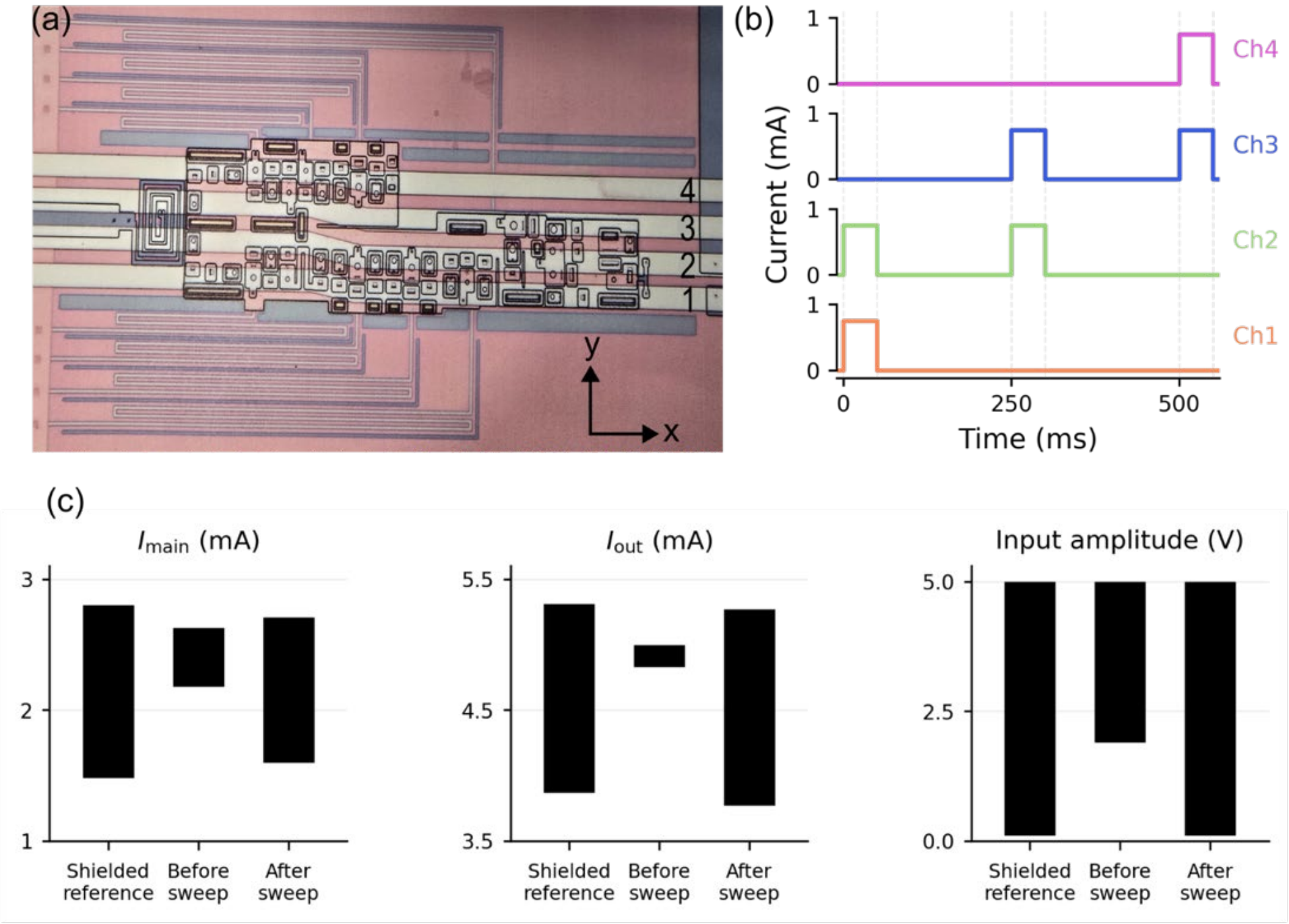

*Figure 8: Recovery of SFQ circuit operating margins using integrated flux-management drivelines and vortex-management layer. (a) Optical image of the multilayer circuit showing the four Nb flux-management drivelines, labeled 1–4. (b) Paired-sweep sequence used for vortex displacement. Adjacent drivelines are activated simultaneously with 0.75 mA, 50 ms current pulses, with a 200 ms interval following each pulse pair. (c) Operating margins of the main bias current $I_{main}$ output bias current $I_{out}$ and input-drive amplitude measured with double magnetic shielding (reference), unshielded setup, and following one representative paired-sweep sequence applied for the unshielded sample. All biases and input signal are measured at room temperature and applied via attenuators. Removal of the shields substantially reduces the operating margins, while pulsing recovers broad operating margins approaching those measured under the shielded reference conditions.*

## Methods

### *Dual $T_c$ superconducting integrated circuit fabrication process*

The fabrication of the dual-transition-temperature superconducting integrated circuits is performed on a 150 mm high-resistivity silicon wafer, scaled to an advanced 7-superconducting-layer architecture featuring high kinetic inductance circuit biasing, symmetric ground planes, and active flux sweeping. Processing begins by depositing and patterning the high-$T_c$ NbN layer (MN2, 40 nm, $T_c \sim 14$ K) directly on the silicon substrate to define dedicated flux dump sites, immediately encapsulated by a conformal 50 nm low-loss SiN dielectric layer. Above this, the high kinetic inductance NbN layer (MN1, 40 nm, targeted for 8.5 pH/sq, $T_c \sim 11$ K) is deposited and patterned to serve as compact, high-inductance bias lines to feed bias current into the SFQ circuitry. The IN1 bilayer dielectric (50 nm low-loss SiN + 50 nm $SiO_2$) is patterned with vias down to MN1 prior to depositing the lower niobium ground plane (M0, 200 nm Nb), followed by the 1st CMP step to planarize the entire base ground plane stack (see Figure S 16 and Table S1).

The junction and primary wiring layers are subsequently defined above the I0 via dielectric (150 nm $SiO_2$). The junction stack is realized by depositing the base electrode (M1, 200 nm Nb), forming the Al-$AlO_x$ tunnel barrier, depositing the counter electrode (J2, 100 nm Nb), and passivating with anodization (A1, 50 nm $AlO_x + NbO_x$). After the 2nd CMP planarization step, shunt resistors (R2, 80 nm PdAu) are patterned via lift-off. Three dedicated via types—I1J (to J2), I1R (to R2), and I1M (to M1)—are etched to terminate directly into the primary niobium wiring layer (M2, 300 nm Nb), establishing all core circuit and junction interconnects.

The upper stack provides symmetric grounding and active flux manipulation. Above M2, the I2 bilayer dielectric (250 nm low-loss SiN + 250 nm $SiO_2$) is deposited and patterned with vias. The secondary niobium layer (M3, 600 nm Nb) is deposited as a continuous sky-plane ground, mirroring M0 below to establish a low-inductance, symmetric ground-shielded environment for the underlying SFQ logic. Above M3, the I3 via level (250 nm $SiO_2$) is etched, and the uppermost niobium layer (M4, 600 nm Nb) is deposited and patterned to serve as the active flux-sweep line. M4 remains fully exposed at the surface, with contact pad metallization (R3, 300 nm Mo/Pd/Au) landing directly on top of M4 for low-resistance contacts. See also Supplemental Material Figure S17 and Table S2 for additional details.

All four samples (Sample A, B, C, and D) reported in this publication and their corresponding datasets (figures) are summarized in Figure S1 and Table S 1, in the Supplementary Material.

### *Scanning SQUID Microscopy*

Scanning Superconducting QUantum Interference Device (SQUID) measurements were performed in a Bluefors LD250 dilution refrigerator. A SQUID is a highly sensitive magnetic field to voltage transducer[50–53]. This quantum sensing technique allows for immense sensitivity, and thus the field coils can be made on the order of micrometers. For the measurements in this work, the pickup loop of the SQUID used had a radius of 2.5 μm for both Sample A and B. The SQUID used to scan Sample C had a radius of 1 μm. Using this microscope, images are generated by scanning the SQUID in a raster fashion parallel to the surface of the sample using our lab-built piezoelectric microscope[54–57]. A typical distance of the pickup loop above the sample is 0.5-1 μm for the measurements in this work.

## Data availability

The data supporting this study are available on request from the corresponding author.

## Acknowledgements

We would like to acknowledge the Army Research Office for the resources to make this work possible via Contract No. W911NF-24-C-0093. Any opinions, findings and conclusions or recommendations expressed in this material are those of the author(s) and do not necessarily reflect the views of the Army Research Office and the Army Contracting Command.

We thank J. Walter, D. Kirichenko, B. Chonigman for assistance in testing, A. Kirichenko, R. Albu, J. Barbosa for help with SFQ circuit design and verification, L. R. Cadorim and Yu. Polyakov for valuable discussions. Device fabrication was carried out at SEEQC Foundry, electrical testing of SFQ circuits was done using the ICE-T cryocooled system provided by HYPRES.

## Authors Contributions

O.M. conceived and led the project. B.P. led the SSM measurements, performed the SSM data analysis, and drafted the initial manuscript. J.Bedard helped set up the SSM experiments, contributed to the SSM measurements, and trained other team members. R.L. contributed to the pulsing hardware and software. J. Britton assisted with the SSM experiments, J.F. assisted with SSM code development, K.J. developed the simulation methods and models and co-supervised the numerical modelling and analysis. L.S. and T.H. contributed to the circuit layout and SQUID designs. J.A.D. contributed to the optimization of the simulation models. P.R. contributed to the theoretical framework and thermal modelling underlying the simulations. C.J. supervised the numerical modelling and analysis. Experiments with SFQ circuits were performed by A.D. with assistance from J.H. and O.M. D.Y. led the fabrication of samples. I.S. supervised the SSM experiments. OM, DY, C.F, K.J., I.S co-invented the dual critical temperature circuit concept and designs. All authors contributed to manuscript preparation.

## Competing Interests statements

The authors declare no competing interests.

## Additional Information

Supplementary information.

**Correspondence and requests for materials** should be addressed to Oleg Mukhanov at omukhanov@seeqc.com

# Supplementary Materials for

# **Overcoming Stochastic Flux Trapping in Superconducting Circuits**

Brenna Petrelli, Joshua Bedard, Anthony D’Addario, Ryan Laing, Jonah Britton, Jacob Franklin, Kyle Jackman, Lieze Schindler, Johannes Delport, Tessa Hall, Paul Rossouw, Joel Howard, Coenrad Fourie, Daniel Yohannes, Ilya Sochnikov[♦], and Oleg Mukhanov[♦*]

*Brenna Petrelli, Joshua Bedard, Ryan Laing, Jonah Britton, and Jacob Franklin are with the Department of Physics at the University of Connecticut, Storrs, CT, 06269 USA*

*Ilya Sochnikov is with the Institute of Material Science, The Department of Material Science and Engineering, and The Department of Physics at the University of Connecticut, Storrs, CT, 06269 USA. (e-mail: ilya.sochnikov@uconn.edu)*

*Kyle Jackman and Johannes Delport are with SUN Magnetics, Stellenbosch, 7600, South Africa.*

*Lieze Schindler, Tessa Hall, Coenrad Fourie, and Paul Rossouw are with SUN Magnetics & Stellenbosch University, South Africa.*

*Anthony D’Addario, Joel Howard, Daniel Yohannes, and Oleg Mukhanov are with SEEQC, Inc., Elmsford, NY, 10523, USA.*

[♦] Equal contribution

[*] Corresponding author. Email: omukhanov@seeqc.com

This supplementary material contains extended data including SSM images, graphical data, fabrication process details, and additional electrical measurements of the SFQ circuit in shielded and unshielded setups not reported in the main text as well as images of the devices under test taken by an optical microscope. The following material is intended to share a greater volume of detail and support for our reported experimental findings.

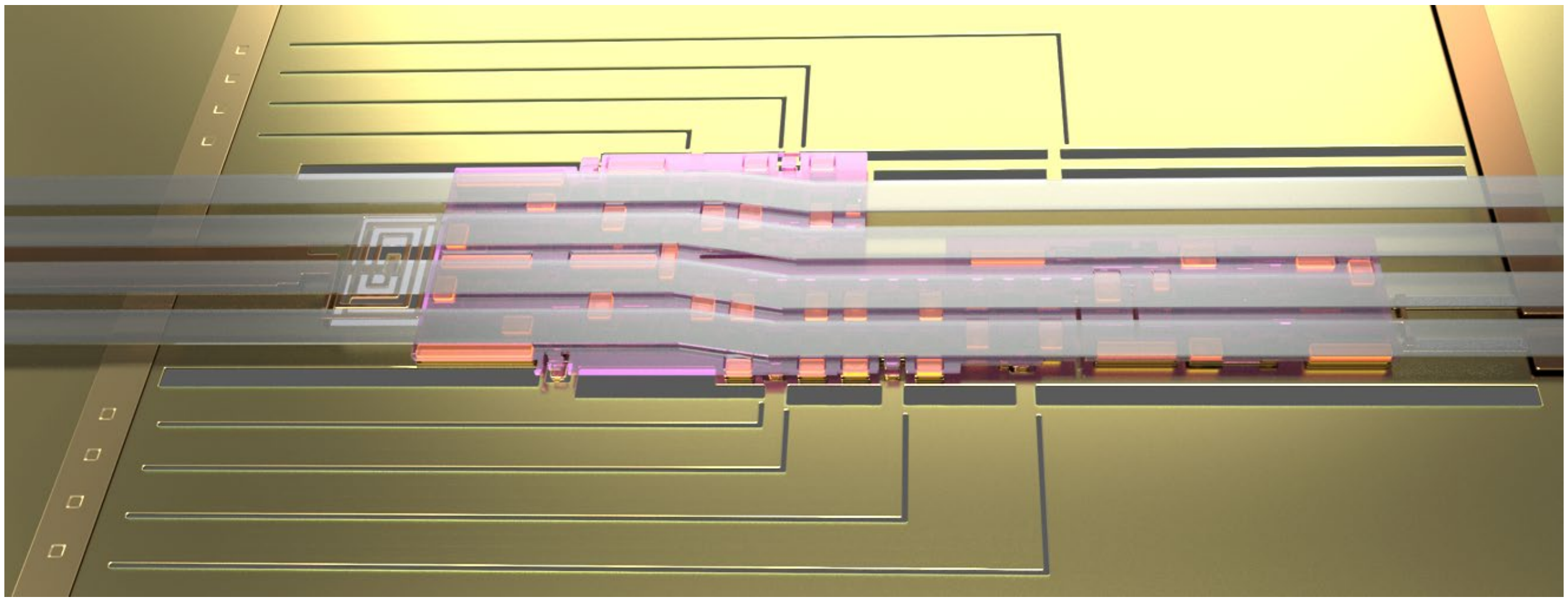

# Contents

# S1. Dataset reference table

| Main Text Figure | SM Figure | Sample/Area | Number of SC Layers |
| --- | --- | --- | --- |
| Figure 1 | Figure S1, Figure S11-S13 | Sample A | 2 |
| Figure 2 (Sun Mag) | NA | | 2 |
| Figure 3 | NA | Sample A | 2 |
| Figure 4 | Figure S2-Figure S10 | Sample B/ Area 1 | 2 |
| Figure 5 | NA | Sample B/Area 1 | 2 |
| Figure 6 | Figure S14, Figure S15, Figure S16 | Sample B/Area 2 | 2 |
| Figure 7 | NA | Sample C | 5 (6 metal) |
| Figure 8 | Figure S17, Table S2, Figure S18, Figure S19 | Sample D | 7 (8 metal) |

*Table S 1. A list of chips (samples) reported in this work and the figures showing the datasets measured in these samples.*

# S2. Sample Micrographs

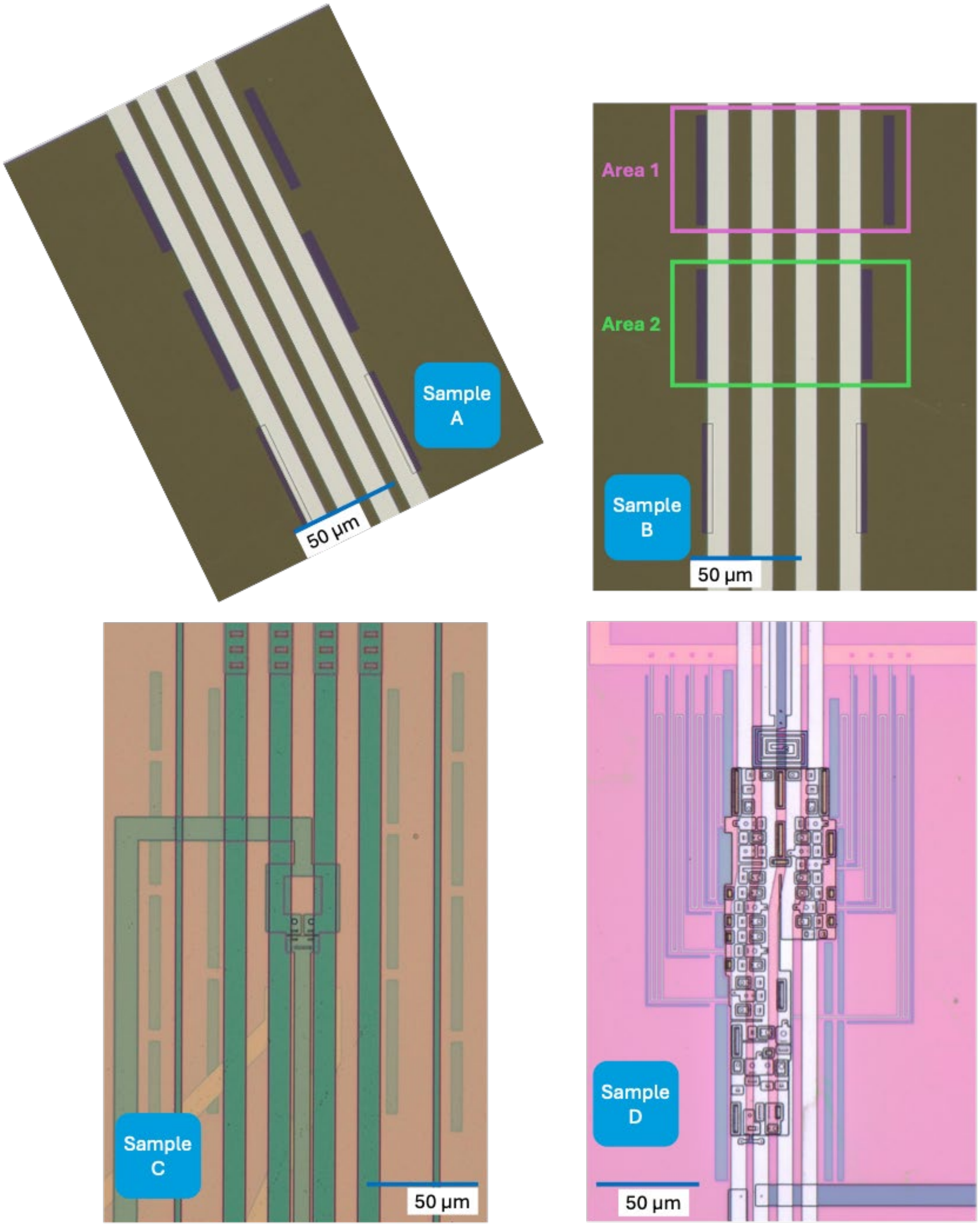

*Figure S 1. Images taken by an optical microscope of tested devices as labeled in main text. Sample A is the 10 µm line width by 5 µm line spacing. Sample B is the 10 µm line width by 10 µm line spacing. Labeled on Sample B are the two moat configurations tested (Area 1 and Area 2). Sample C is an image of the DC SQUID, a six-metal layer device. Sample D is a standard SFQ circuit (dc/SFQ converter with RS flip-flop, Josephson Transmission Line (JTL) stages, and Toggle flip-flop SFQ/dc converter) fabricated with an 8 metal layer process depicted in Fig. S 17.*

# S3. Scanning SQUID Microscopy Images

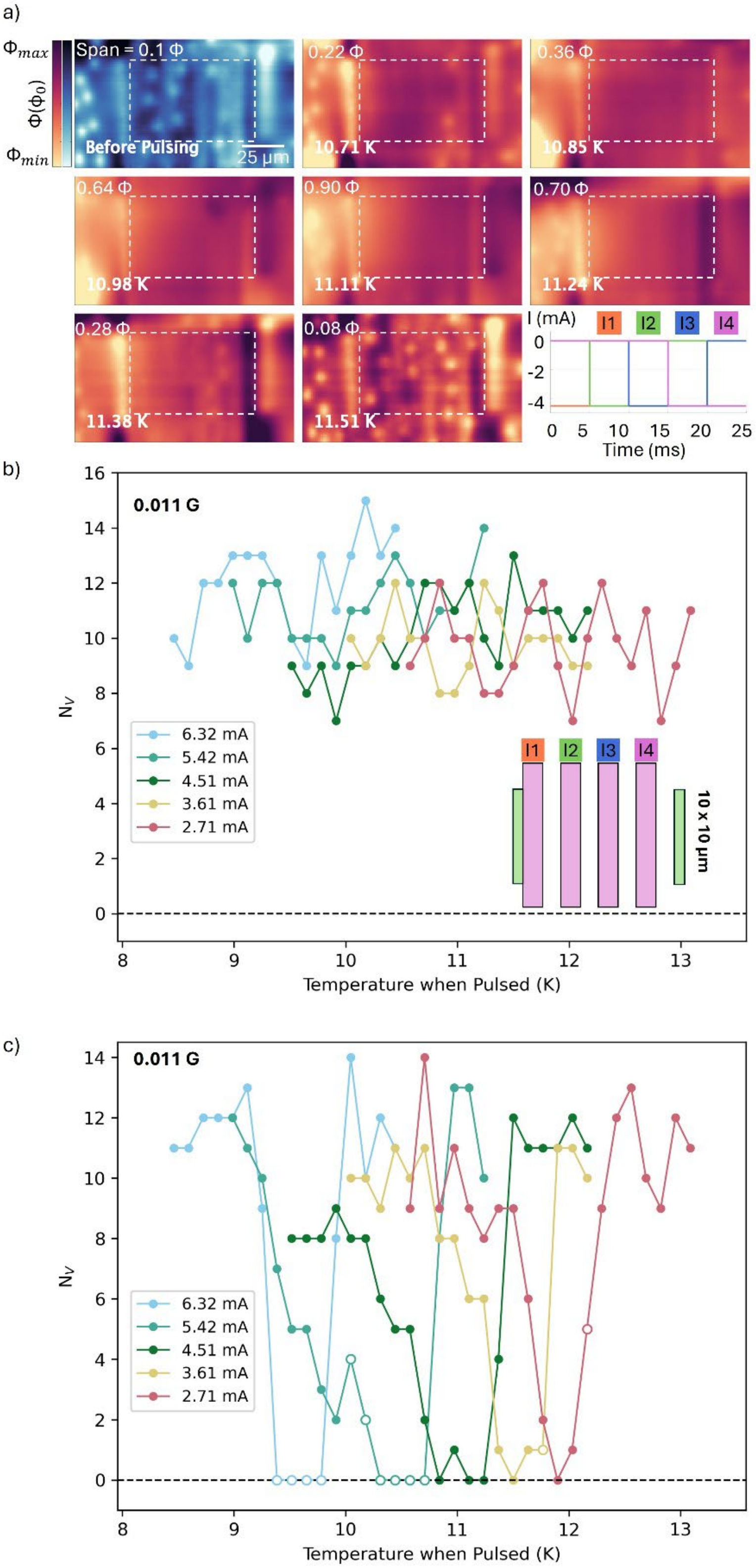

*Figure S 2. Extended data set (extension of Figure 3 in main text) showing the dependence of optimal clearing range on pulse temperature using discrete pulse amplitude values applied to drivelines as presented in the pulsing diagram in Figure S3 (a). Dimensions of SSM images measure 134 µm in width and 79 µm in height (131 by 77 pixels).*

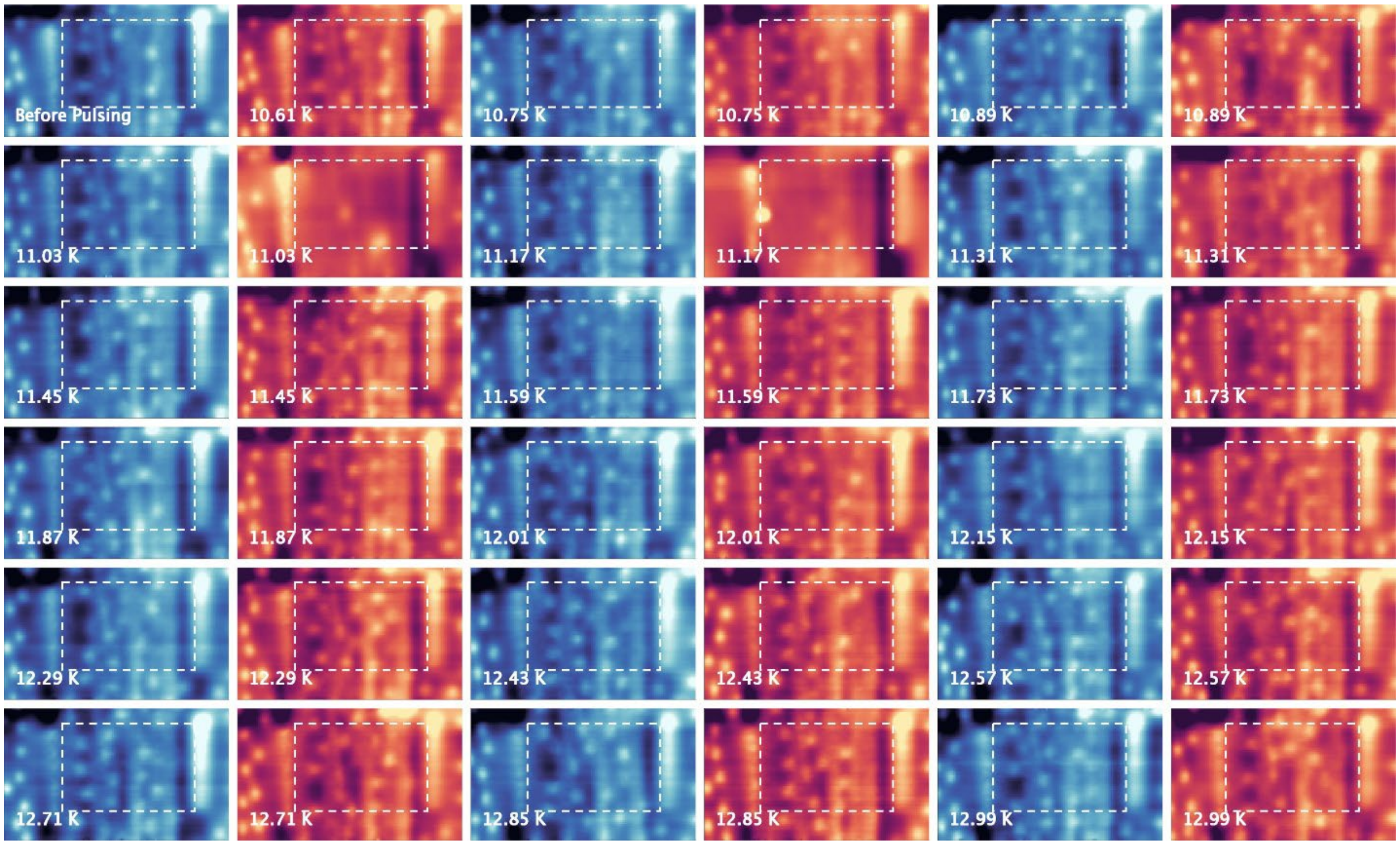

*Figure S 3. Series of SSM images taken before (blue) and after (red) flux clearing procedure at the labeled pulse temperatures and with pulse amplitude of 0.91 mA. Vortex-count data sourced from above images to produce the phase space diagram in Figure 4 of main text. Dimensions of SSM images measure 134 µm in width and 79 µm in height (131 by 77 pixels).*

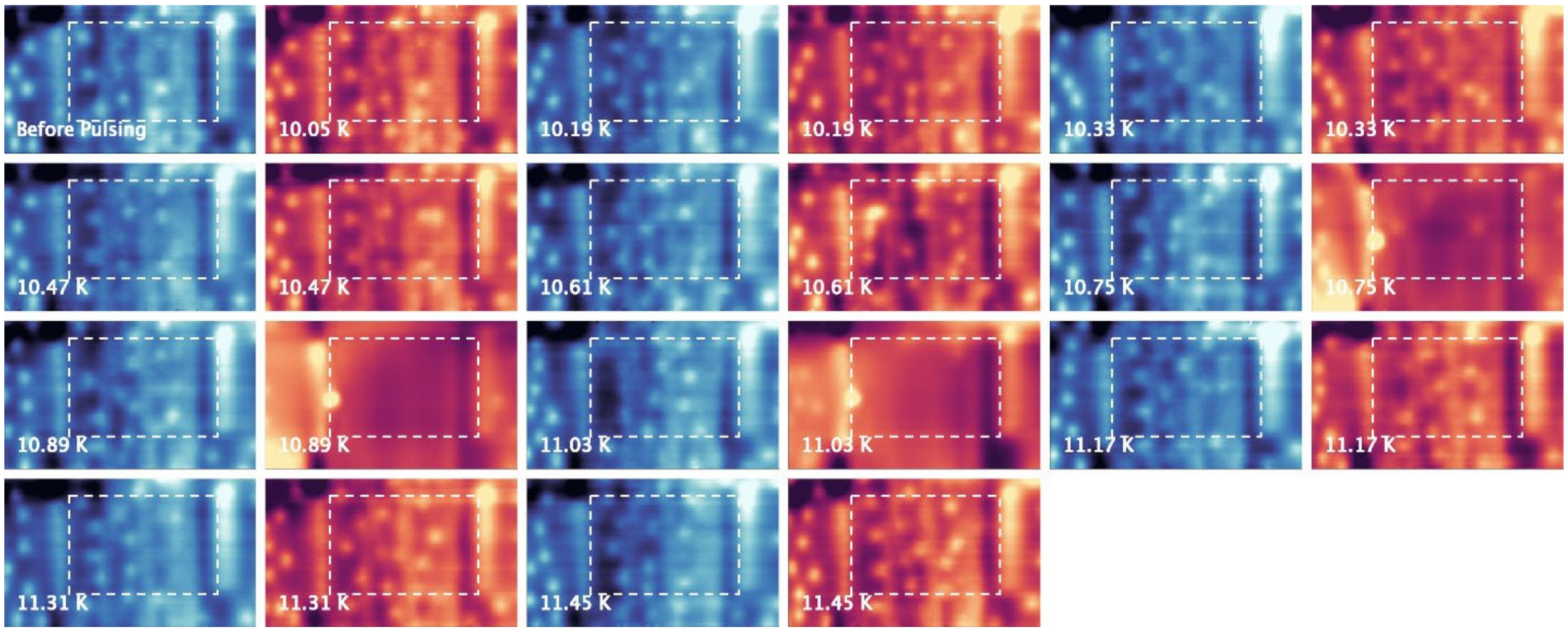

*Figure S 4. SSM images taken for pulse amplitude of 1.81 mA. Vortex-count data sourced from images above to produce the phase space diagram in Figure 4 of main text. Dimensions of SSM images measure 134 µm in width and 79 µm in height (131 by 77 pixels).*

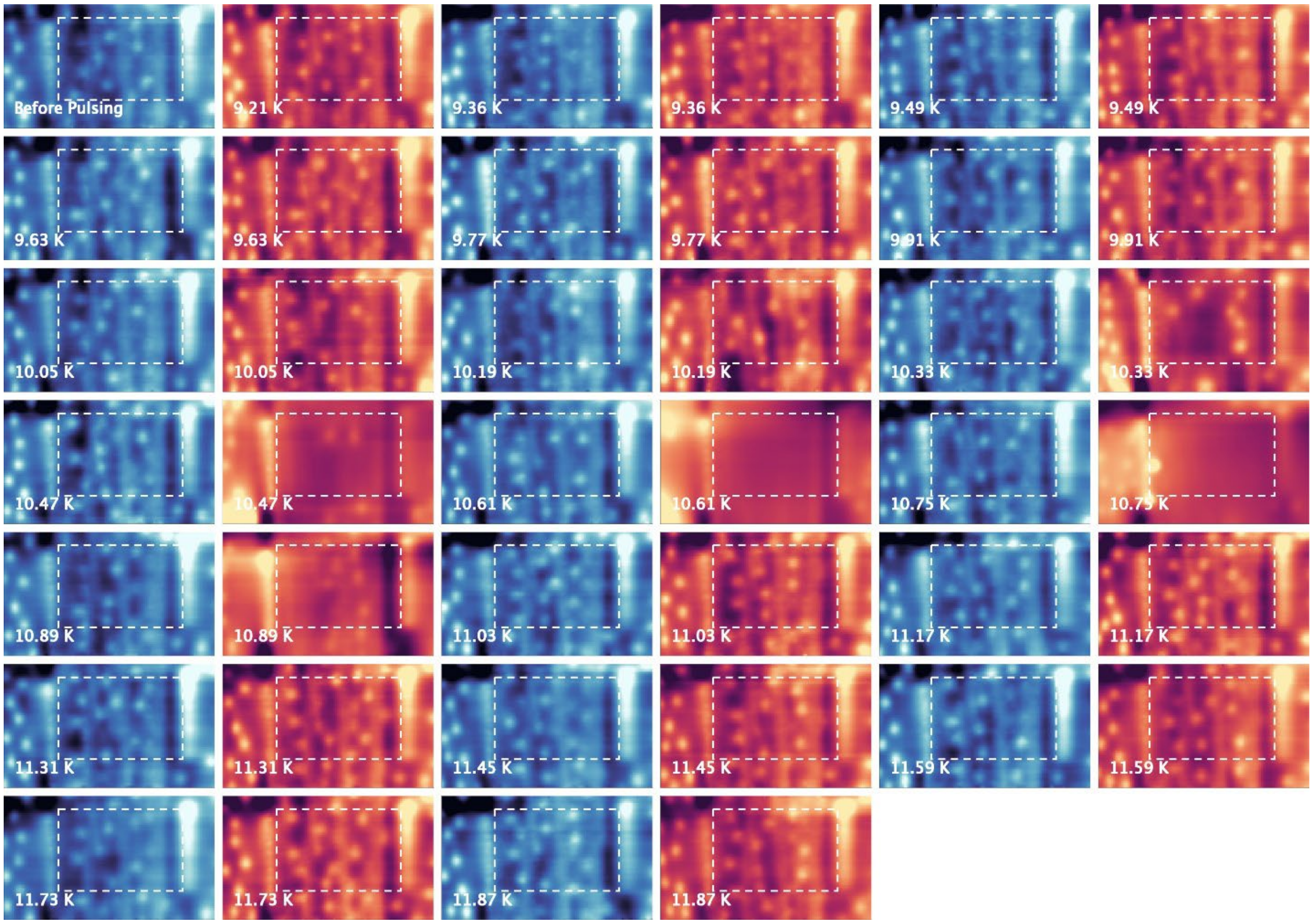

*Figure S 5. Figure S2 (b) and (c) SSM images taken for pulse amplitude of 2.71 mA. Dimensions of SSM images measure 134 µm in width and 79 µm in height (131 by 77 pixels).*

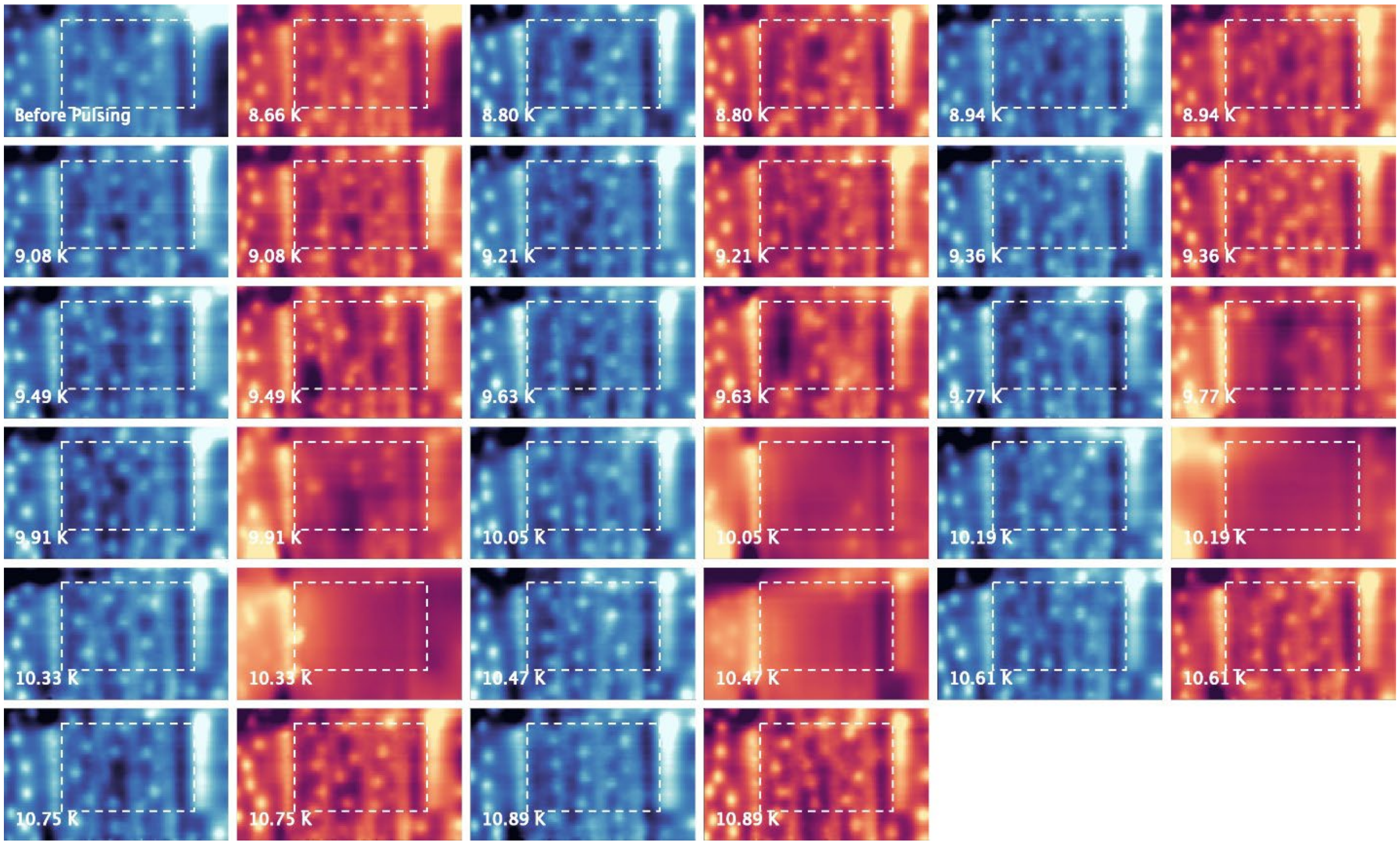

*Figure S 6. Figure S2 (b) and (c) SSM images taken for pulse amplitude of 3.61 mA. Dimensions of SSM images measure 134 µm in width and 79 µm in height (131 by 77 pixels).*

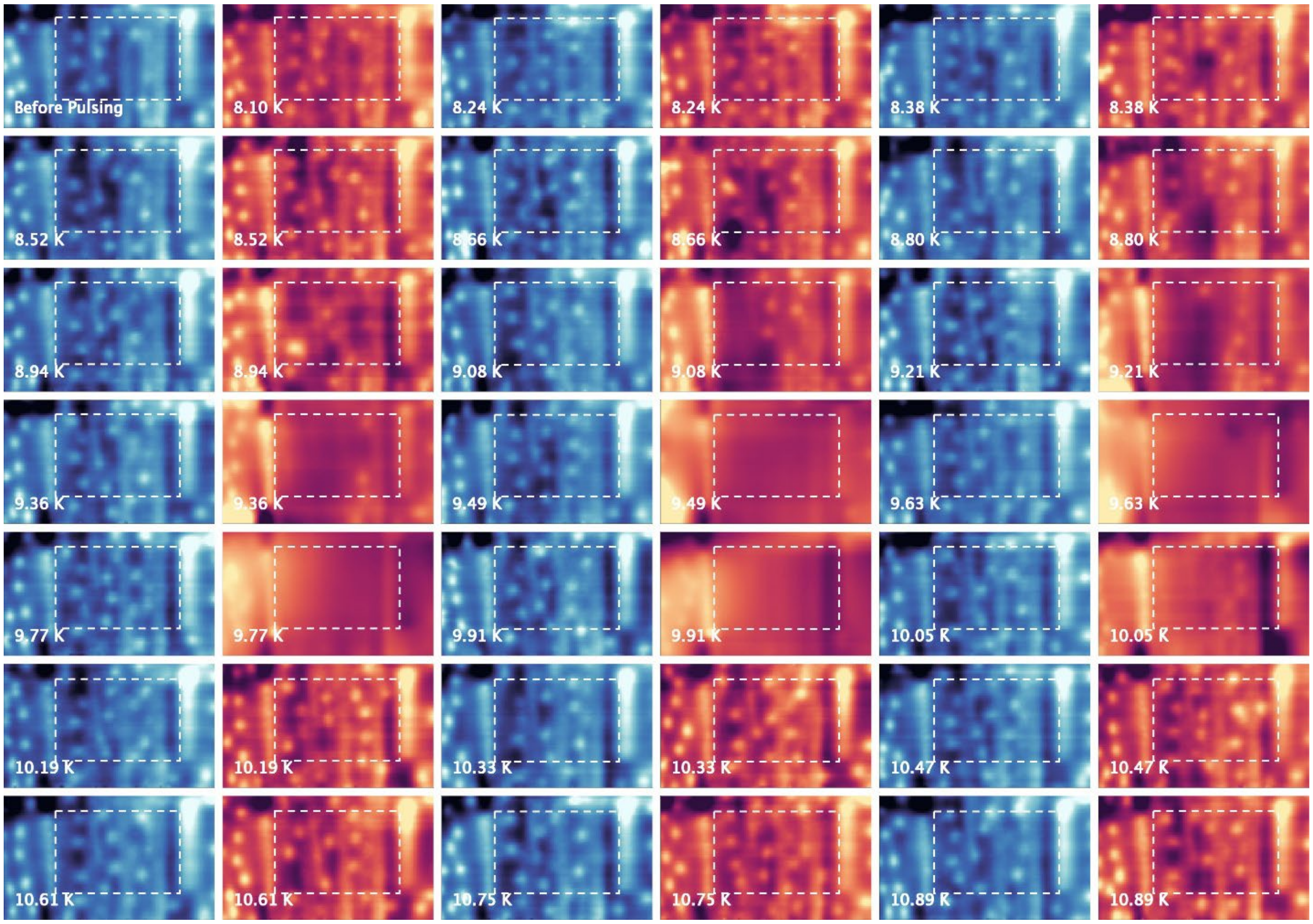

*Figure S 7. Figure S2 (b) and (c) SSM images taken for pulse amplitude of 4.51 mA. Dimensions of SSM images measure 134 µm in width and 79 µm in height (131 by 77 pixels).*

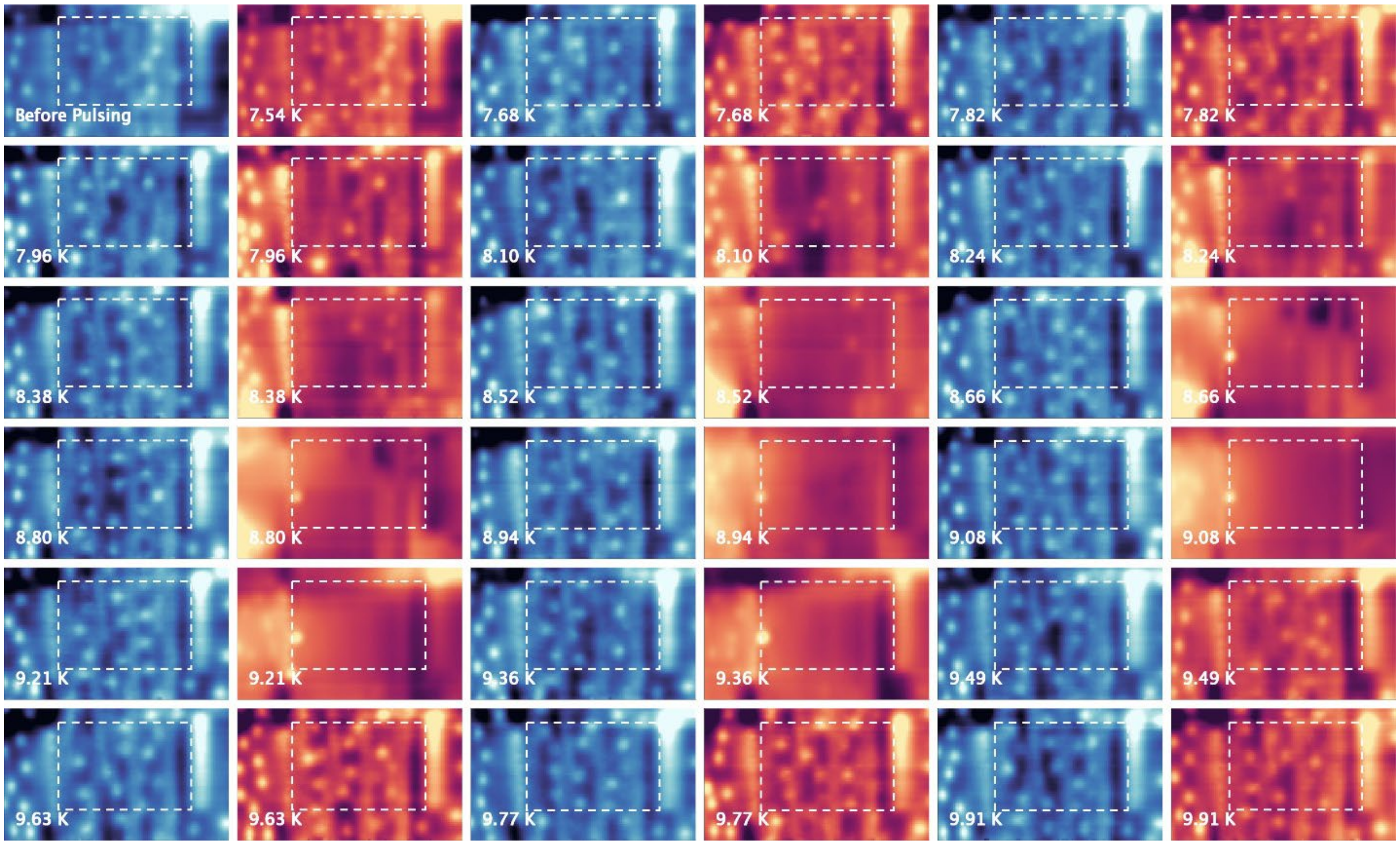

*Figure S 8. Figure S2. (b) and (c) SSM images taken for pulse amplitude of 5.42 mA. Dimensions of SSM images measure 134 µm in width and 79 µm in height (131 by 77 pixels).*

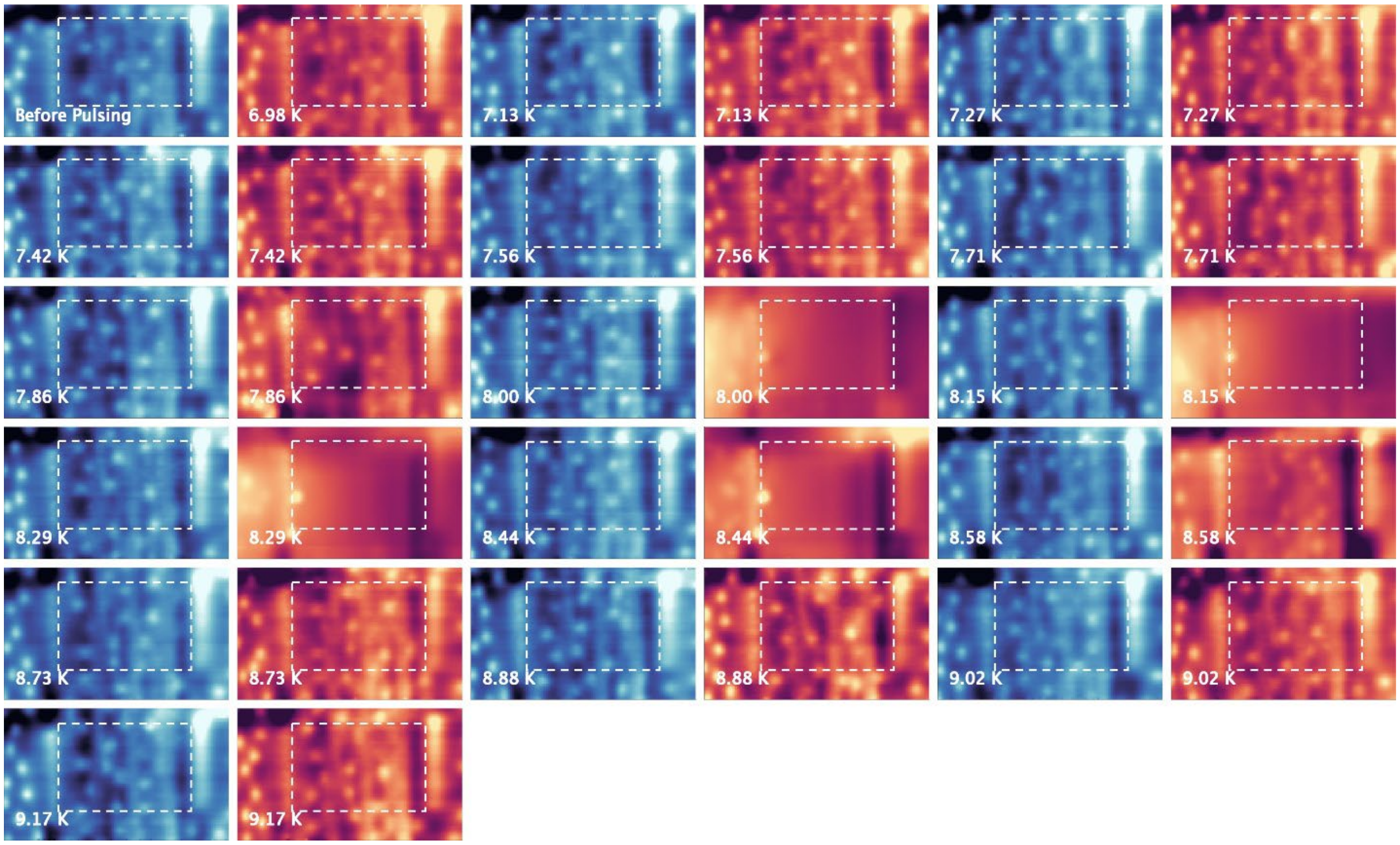

*Figure S 9. Figure S2 (b) and (c) SSM images taken for pulse amplitude of 6.32 mA. Dimensions of SSM images measure 134 µm in width and 79 µm in height (131 by 77 pixels).*

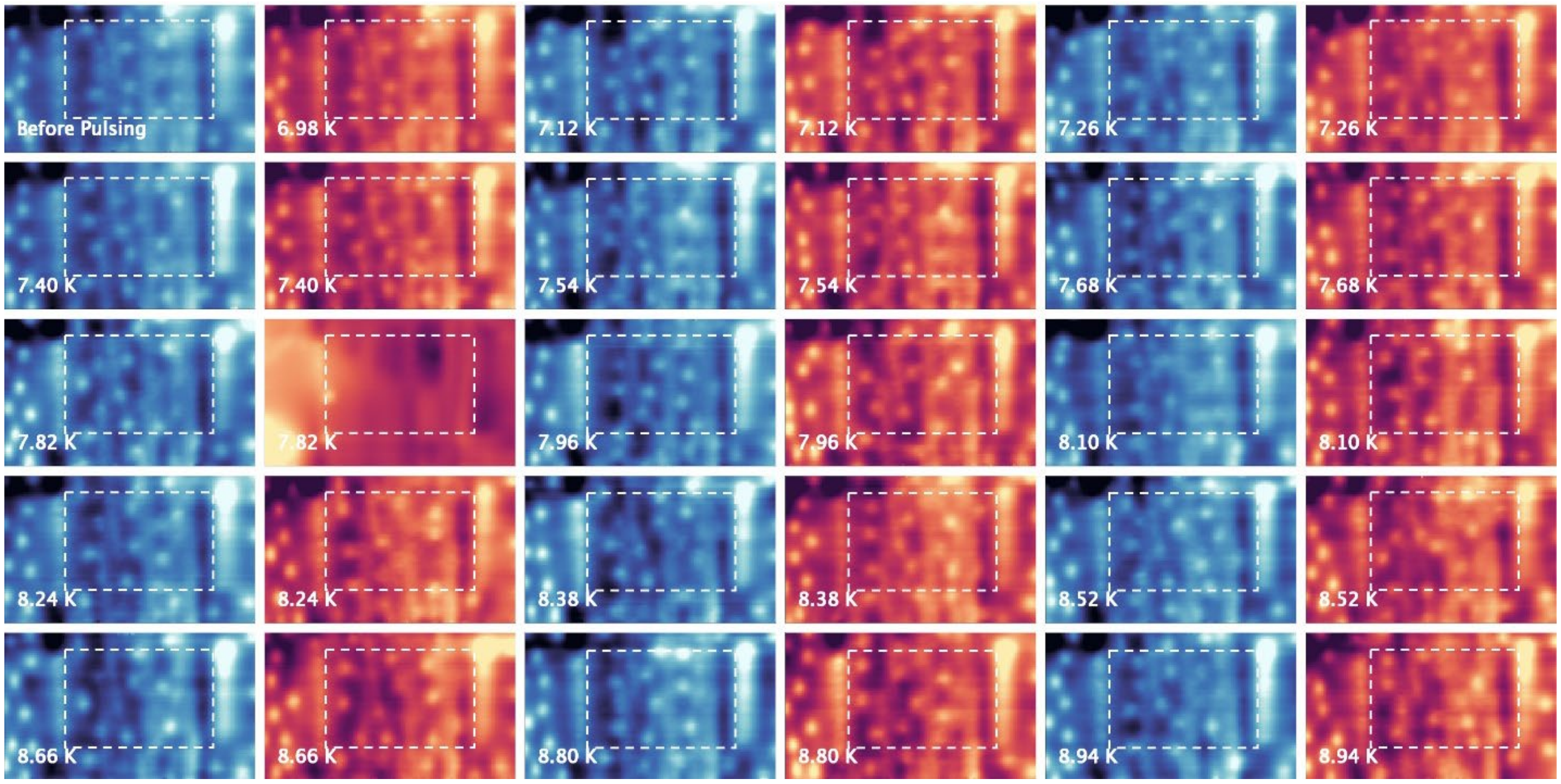

*Figure S 10. SSM images taken before and after applying a pulse of pulse amplitude 7.22 mA to drivelines. Vortex-count data sourced from images above to produce phase space plot in Figure 4 of main text. Dimensions of SSM images measure 134 µm in width and 79 µm in height (131 by 77 pixels).*

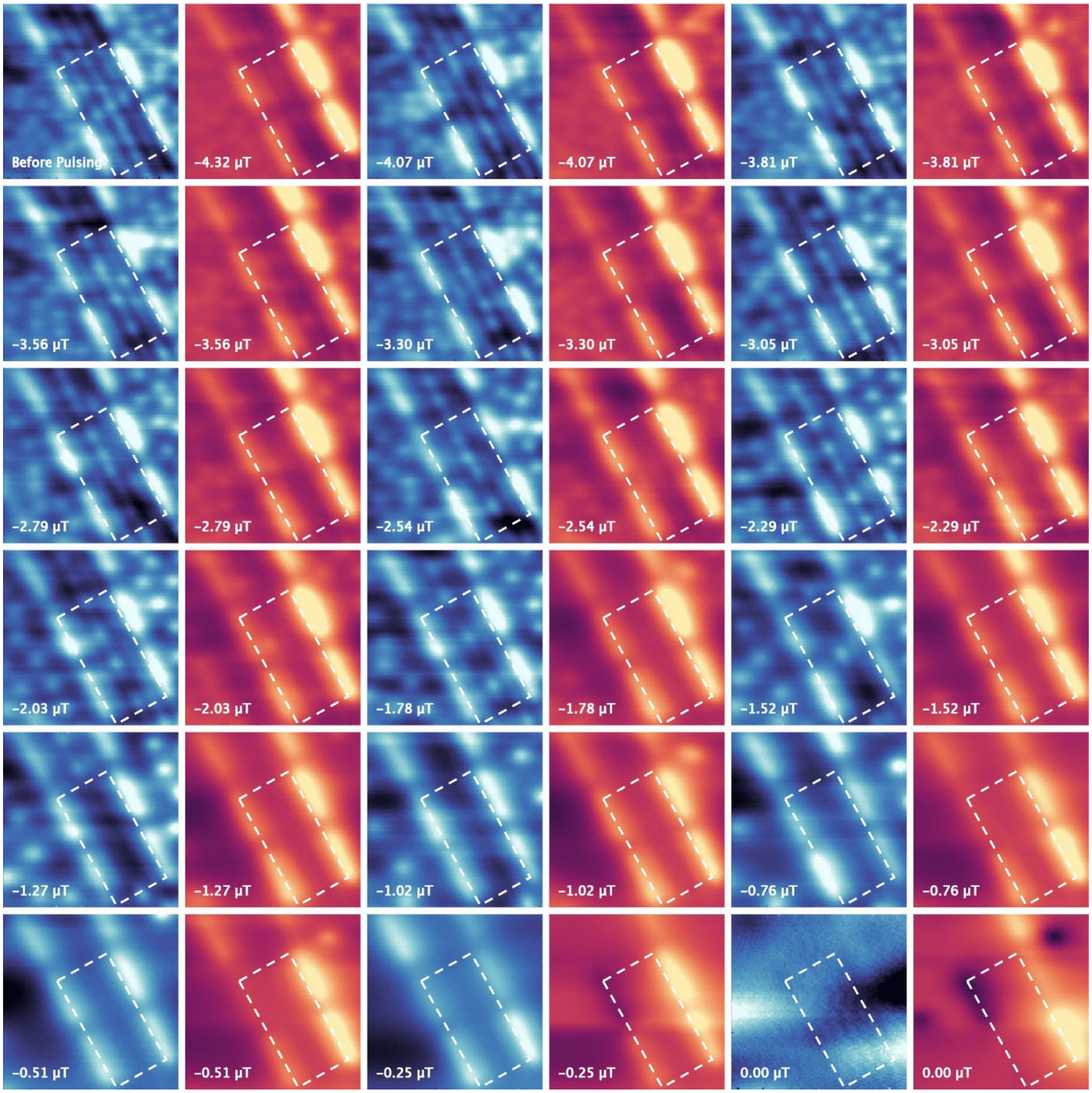

*Figure S 11. SSM images depicting the dependence of optimal clearing parameters on applied field. This data was taken with negative applied fields which produce bright vortices in our colorway. Dimensions of SSM images measure 164 µm in width and 164 µm in height (97 by 97 pixels).*

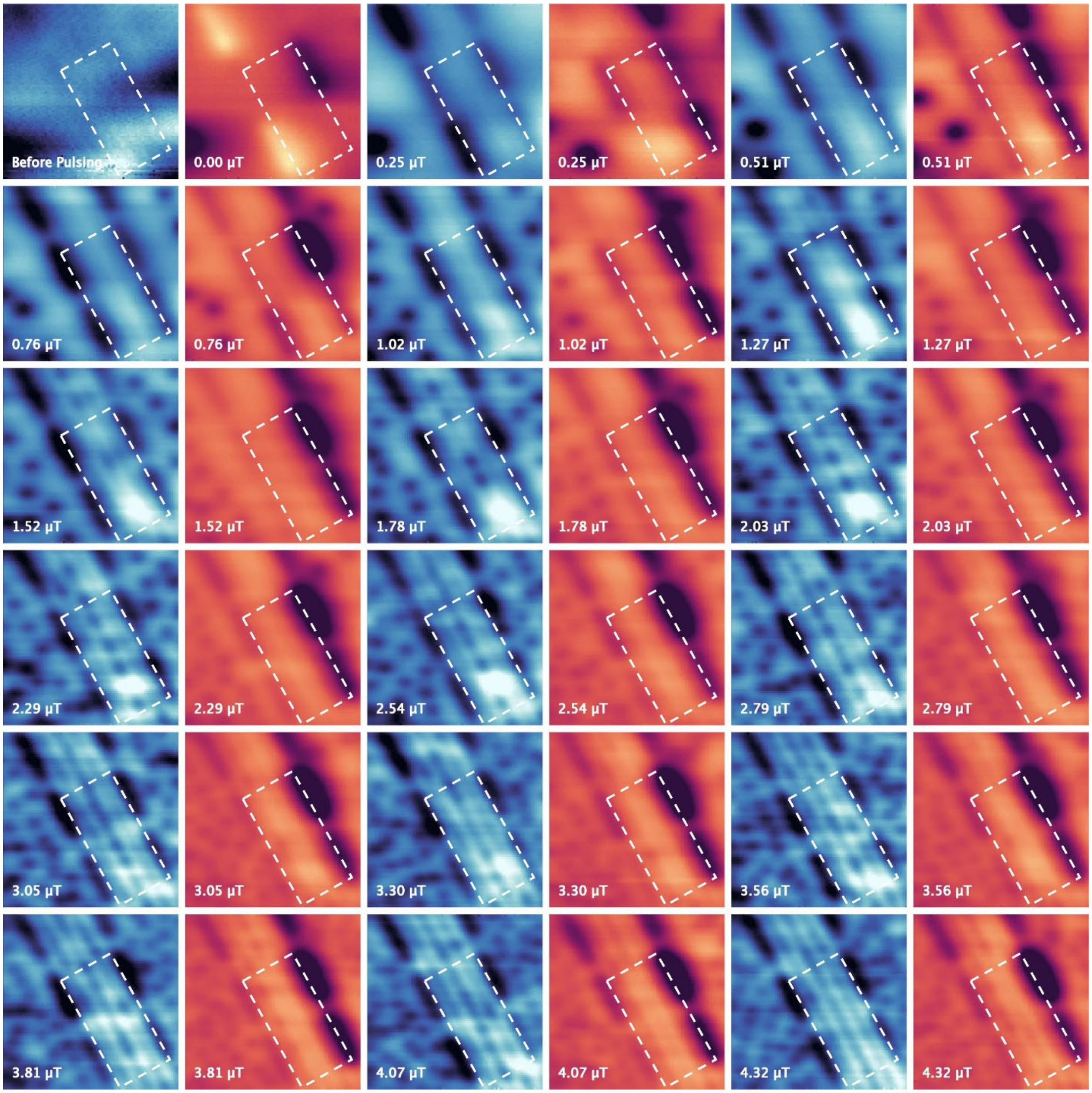

*Figure S 12. Continuation of field dependence investigation shown in Figure S 11. This data was taken with positive applied fields, producing dark vortices in our magnetic images. Note: The pulse amplitudes were inverted, and the driveline pulse order was reversed such that the direction of the Lorentz force acting on vortices remained consistent with the previous half of this field series (data shown in Figure S 11). Dimensions of SSM images measure 164 µm in width and 164 µm in height (97 by 97 pixels).*

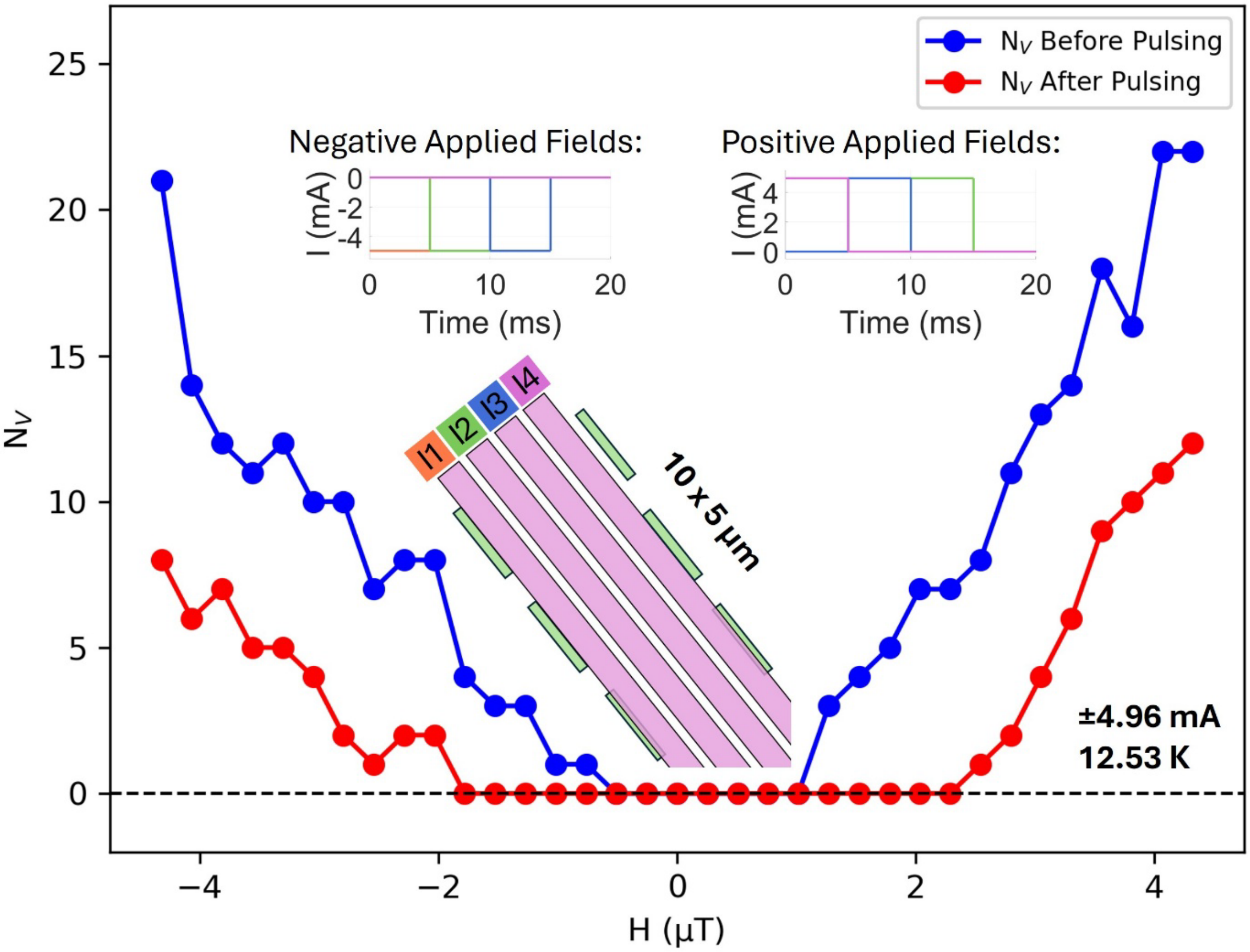

*Figure S 13. Vortex count plot for data displayed in Figures S 11 and S 12. This graph demonstrates the dependence of flux clearing on vortex density for Sample A.*

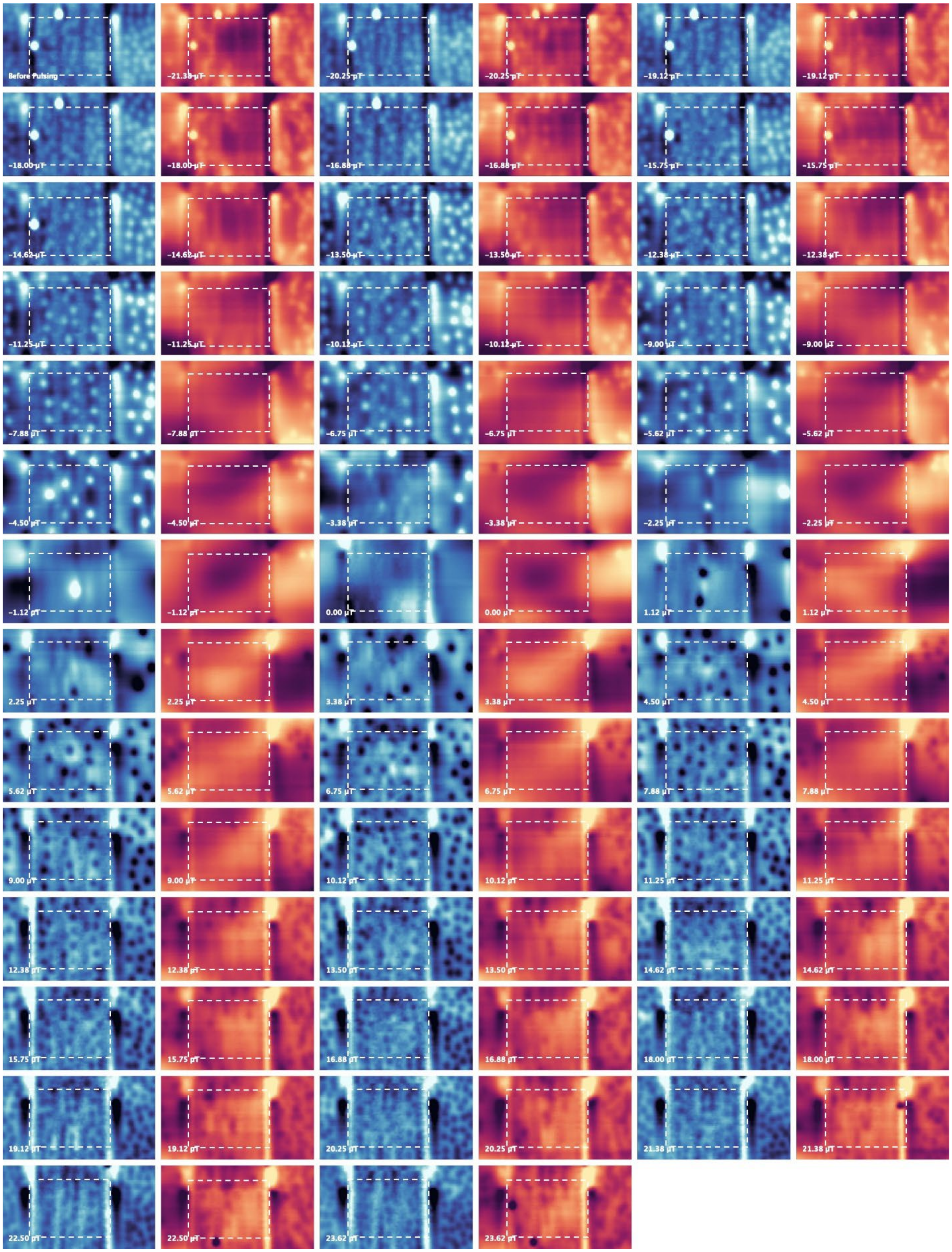

*Figure S 14. SSM images taken in exploration of the dependence of optimal clearing parameters*

*on applied field for Sample B Area 2. Dimensions of SSM images measure 126 µm in width and 79 µm in height (161 by 101 pixels).*

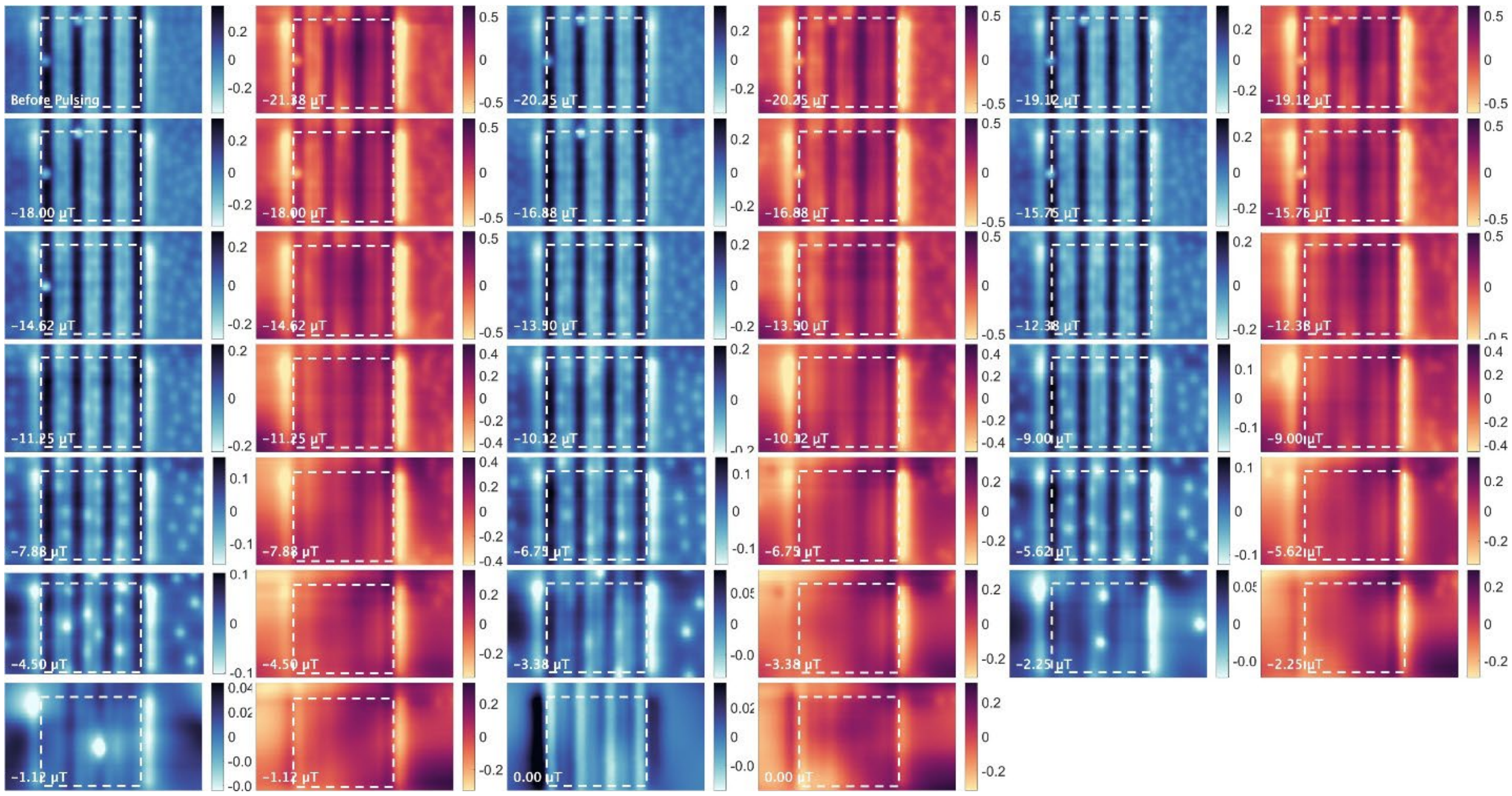

*Figure S 15. Raw magnetic images showing field dependence of Sample B Area 2 with no line-by-line subtraction applied during processing. Mosaic shows negative fields only. The color bars attached to each image are in units of* $\Phi(\Phi_0)$*. Dimensions of SSM images measure 126 µm in width and 79 µm in height (161 by 101 pixels).*

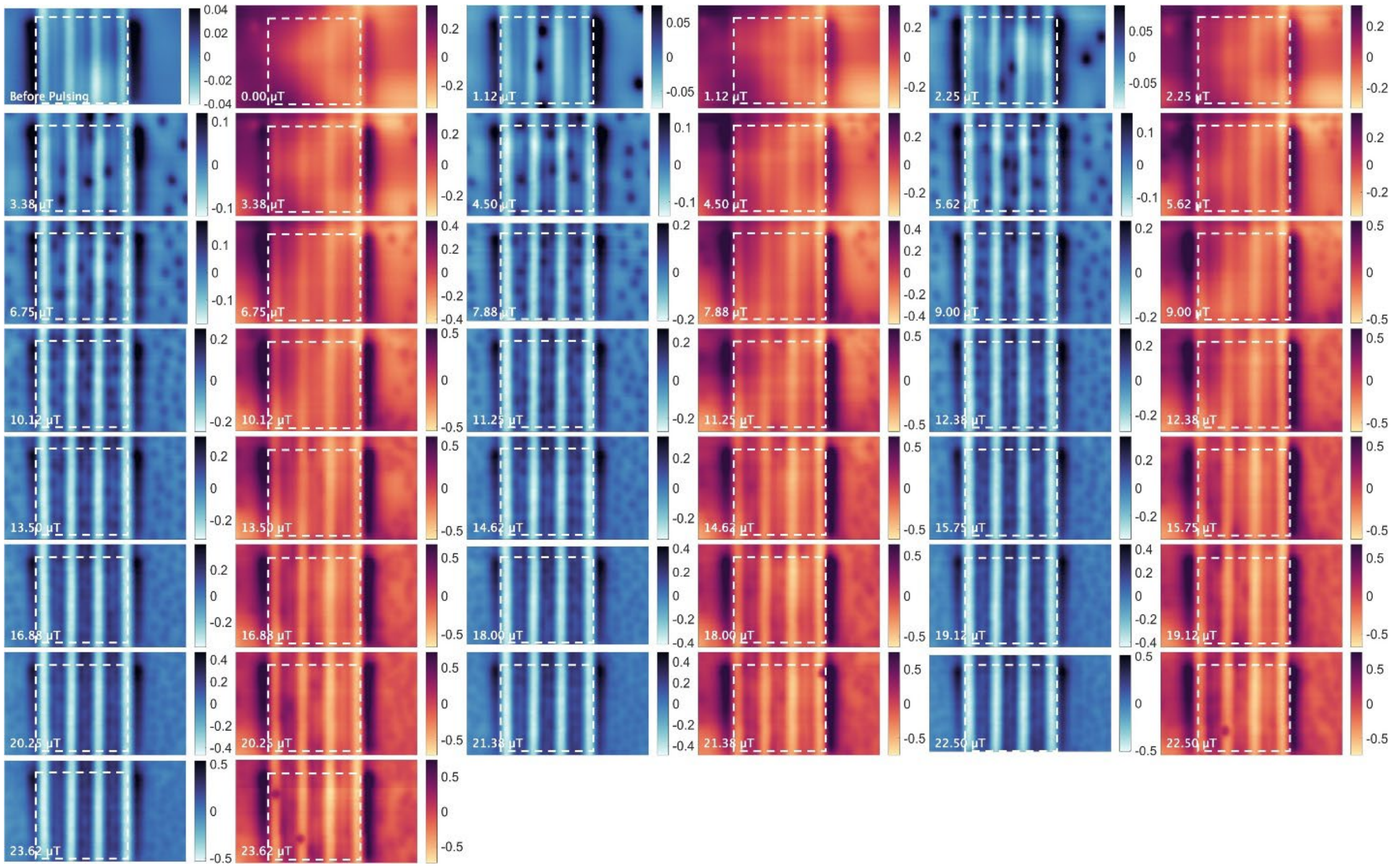

*Figure S 16. Raw magnetic images showing field dependence of Sample B Area 2. Positive applied fields only. Color bars in units of $\Phi(\Phi_0)$. Dimensions of SSM images measure 126 µm in width and 79 µm in height (161 by 101 pixels).*

# S4. Dual-Tc superconducting Integrated circuit process for SFQ circuits

Figure S17 shows the layer stack of superconducting integrated circuit process with 8 metal layers including 7 superconducting layers (2 NbN and 5 Nb layers) and one resistive layer for Josephson junction shunts. It represents further development of standard SEEQC’s 6-layer process SFQ-CL5SL by adding the bottom higher-$T_c$ NbN layer and the top Nb flux-sweeping drive lines.

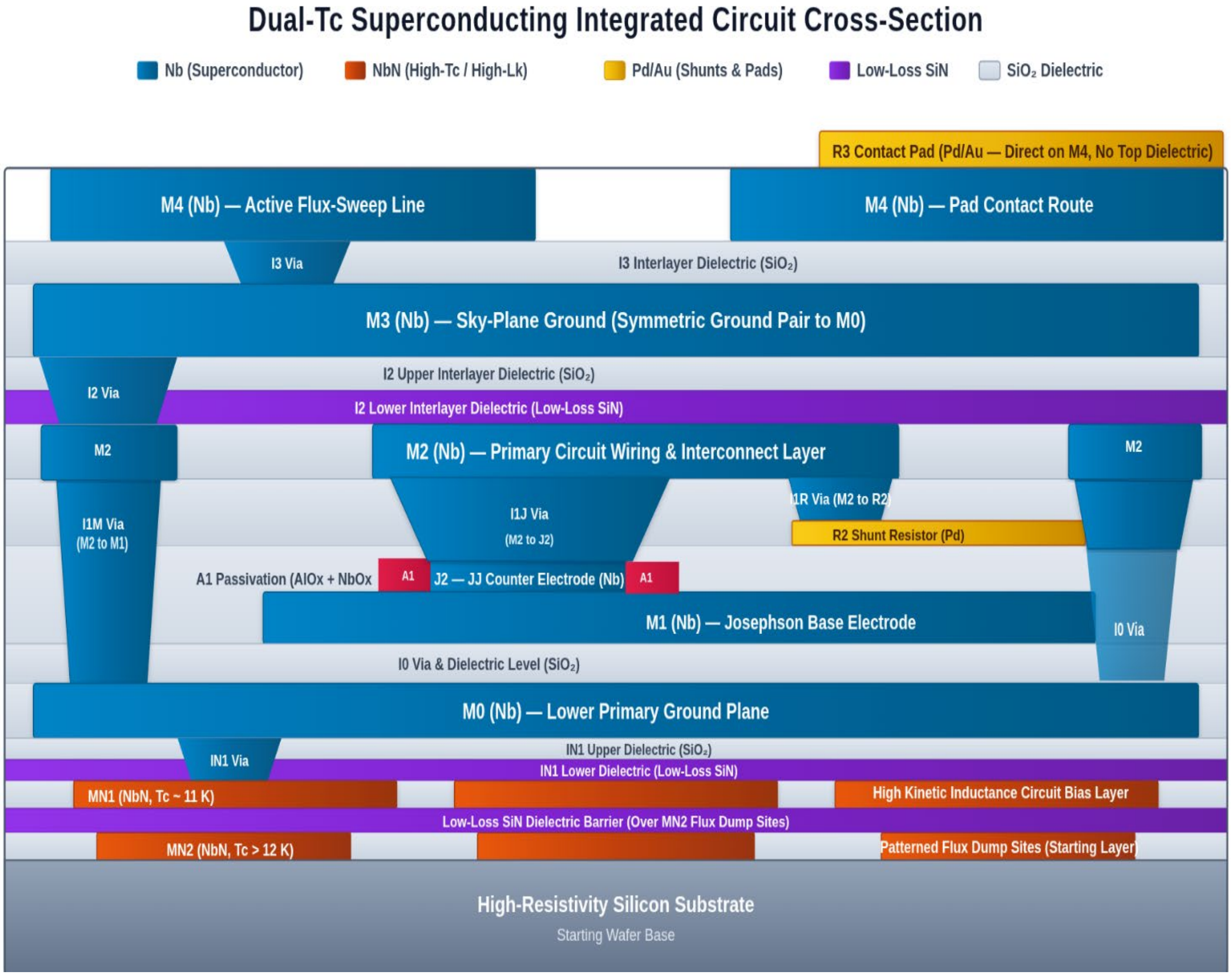

*Figure S 17. A representative cross sectional view of the fabrication stack of the dual-transition-temperature superconducting integrated circuits with 8 metal layers including 7 superconducting and one resistive layers.*

| LAYER | MATERIAL | $T_c$, FUNCTION | ASSOCIATED VIAS / PLANARIZATION |
| --- | --- | --- | --- |
| **M4** | Nb | $T_c$ ~ 8.9 K, flux manipulation (control) lines | R3 (Mo/Pd/Au) deposited directly on top |
| **M3** | Nb | $T_c$ ~ 8.9 K, upper ground plane/ skyplane (symmetric to M0) | I3 via ($SiO_2$) |
| **M2** | Nb | $T_c$ ~ 8.9 K (circuit inductors) | Outputs 3 vias: I1M (to M1), I1J (to J2), I1R (to R2) |
| **J2** | Nb | $T_c$ ~ 8.9 K, Josephson counter electrode | 2nd CMP planarizes flush; contacted by I1J via |
| **M1** | Nb | $T_c$ ~ 8.9 K, Josephson base electrode, circuit inductors | Contacted by I1M via + A1 passivation |
| **M0** | Nb | $T_c$ ~ 8.9 K, lower ground plane (symmetric to M3) | 1st CMP planarization; I0 via |
| **MN1** | NbN | $T_c$ ~ 11 K, High Kinetic Inductance Layer (HKIL) for larger inductors | IN1 via (SiN + $SiO_2$) |
| **MN2** | NbN | $T_c$ ~ 14 K (vortex-management (holding and transporting) layer, flux dump sites) | Over-coated with SiN |

*Table S2. List of superconducting layers of the dual-transition-temperature integrated circuits.*

# S5. Active vortex management in a full SFQ circuit

## S5.1 Predictive manipulation of trapped vortices in a full SFQ circuit

In addition to the data shown in the main text on the DC-SFQ-DC circuit, we conducted deliberate flux poisoning of the test circuit by displacing or crowding vortices into the sensitive areas of the test circuit. Figure S18 shows some of the results demonstrating predictable deterministic suppression of the bias margins by activating only some of the drive lines to move vortices into the middle of the circuit. Subsequently, we engaged other drive-lines to clear that ‘poisoned’ region. All measurements were made in the unshielded setup in the Earth magnetic field ~ 0.5 G. This controlled flux poisoning and flux clearing of the circuit confirms the sweeping mechanism, which can either suppress or restore the full margins depending on where the magnetic flux is swept.

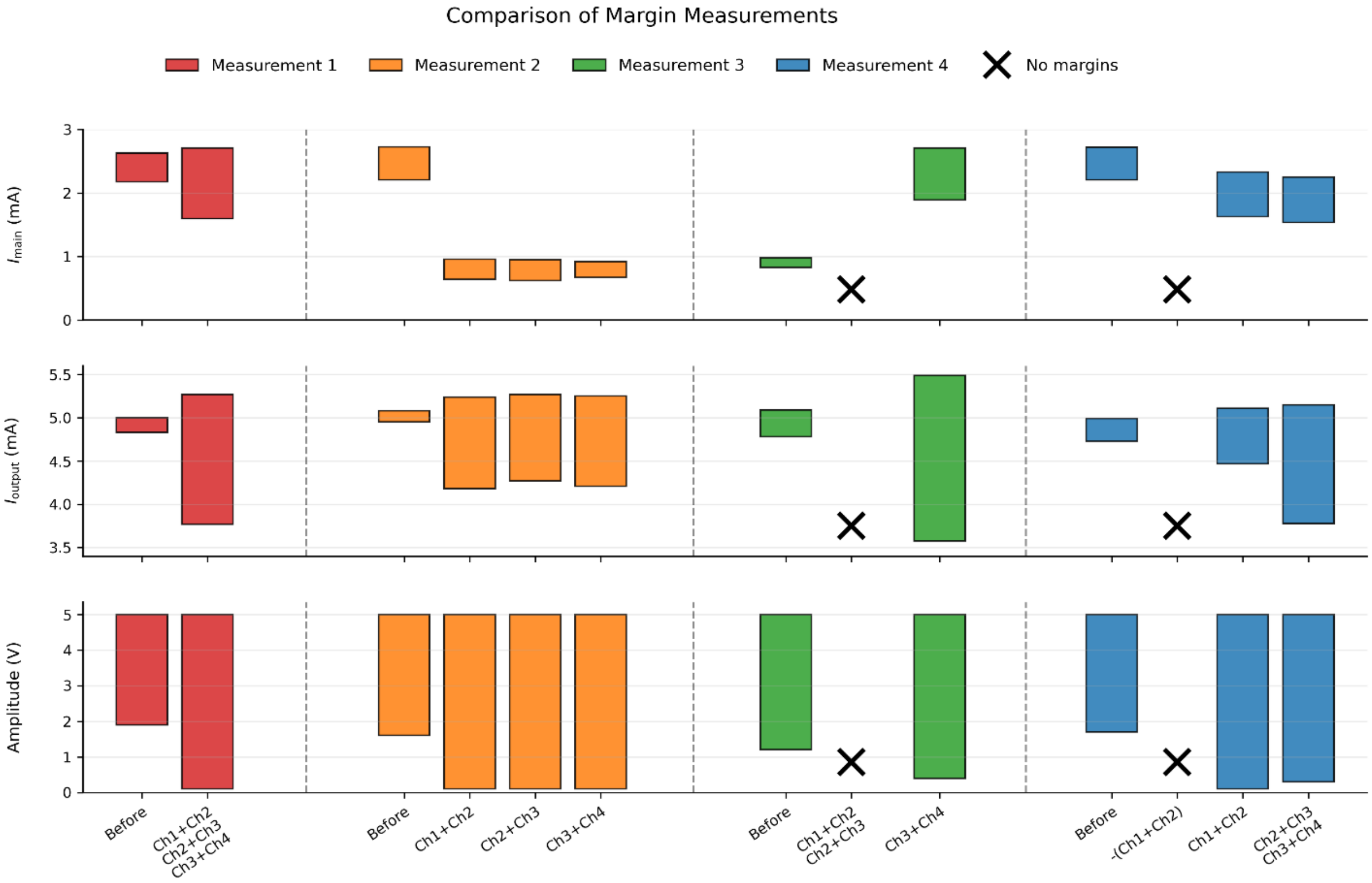

*Figure S 18: Deterministic movement of trapped vortices along the circuit causing predictable changes in bias margins by engaging different combinations of drive lines. Black crosses indicate complete suppression of margins (no operation).*

## S5.2 Reference measurements with a double shield

In order to have a reference baseline and fully evaluate the effect of our flux clearing method, we performed the reference measurements of all margins with a double mu-metal shield providing a shielding factor of $\sim 10^5$. The test circuit is small enough to achieve a repeatable flux-free state (Figure S19). We measured the operating margins following 12 thermal resets with both magnetic shields installed. Each reset consisted of warming the device to 16 K and cooling to 3.5 K before measurement, without applying a flux de-trapping pulse sequence. The main-bias current, $I_{main}$, exhibited two distinct operating regimes across the reset series. Lower-current operating windows were recorded in eight of the twelve runs, while higher-current windows were recorded in the remaining four, corresponding to approximately two thirds and one third of this series, respectively. The higher-current windows were also substantially wider than the lower-current windows. In contrast, the output-bias margins were comparatively consistent across resets, and the circuit operated over the tested input-amplitude interval of 0.1–5 V in every run.

The variation in $I_{main}$ may reflect different trapped-flux configurations near bias-sensitive circuit elements, including the input junctions, that alter the external bias required for operation. Microscope images of this chip revealed defects near the circuit edges, close to the input junctions, that could contribute to this persistent flux trapping. In comparison, another chip with no visible defects consistently exhibited the broader, higher-current operating regime in the performed measurements. This comparison supports a possible connection between trapped flux and variation in the $I_{main}$ margins, although the electrical measurements alone do not establish the location of the trapped flux. These results demonstrate that magnetic shielding and thermal resetting do not uniquely establish the higher-current operating state. Nevertheless, the broad operating windows observed in the shielded measurements provide a useful baseline reference for the unshielded pulse experiments, in which application of the paired-sweep protocol can recover comparably broad operating margins.

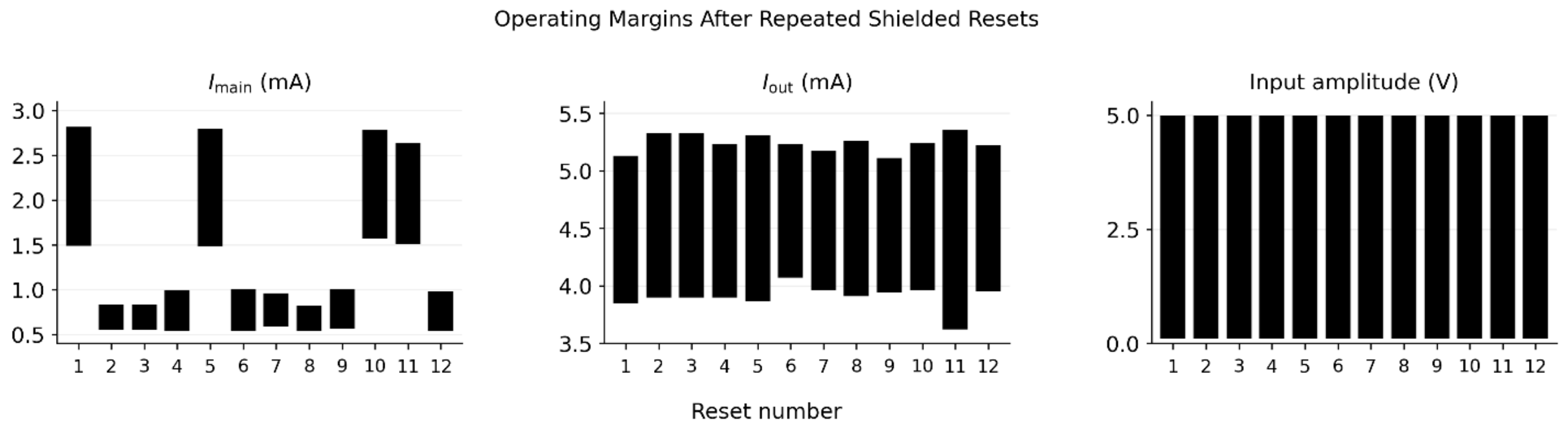

*Figure S 19: Reference measurements: Operating margins after repeated shielded thermal resets**.** Measured operating ranges of the main-bias current $I_{main}$ (left), output-bias current $I_{out}$ (center), and input-signal amplitude (right) for 12 successive resets with both magnetic shields installed. Each reset involved warming the device to 16 K and cooling to 3.5 K before measurement; no flux-de-trapping pulse sequence was applied. Each black vertical bar spans the measured operating interval.*